\documentclass[conference]{IEEEtran}
\usepackage{titlesec}
\titleformat{\subparagraph}[runin]{\normalfont\normalsize\bfseries}{\thesubparagraph}{1em}{}
\IEEEoverridecommandlockouts
\usepackage[utf8]{inputenc}
\usepackage{newunicodechar}
\usepackage{amssymb}
\newunicodechar{↔}{\leftrightarrow}
\usepackage{siunitx}
\usepackage{booktabs}
\newunicodechar{≈}{\approx}
\newunicodechar{≤}{\ensuremath{\leq}}

\usepackage{graphicx}  
\usepackage[inkscape]{svg}
\usepackage{adjustbox}
\newunicodechar{ }{\,}
\newunicodechar{ }{\,}
\usepackage[usenames,dvipsnames]{xcolor} 
\usepackage[table,xcdraw]{xcolor}
\usepackage{colortbl} 
\usepackage{stmaryrd}
\usepackage{stfloats}
\fnbelowfloat

\usepackage[dvipsnames]{xcolor}
\usepackage{soul}

\usepackage{algorithm}  
\usepackage{algorithmicx}  
\usepackage[noend]{algpseudocode}
\usepackage{amsmath}

\algnewcommand\And{\textbf{and} }

\usepackage[noadjust]{cite}

\usepackage{amsmath,amssymb,amsfonts}
\usepackage{mathabx}
\usepackage{mathtools}
\usepackage{graphicx}
\usepackage{textcomp}
\usepackage{url}
\usepackage{caption, subcaption}
\usepackage{hyperref}
\usepackage{svg}
\usepackage[normalem]{ulem}
\useunder{\uline}{\ul}{}
\usepackage{float} 
\usepackage{listings}[language=C++]
\usepackage{multirow}
\usepackage{enumitem}
\usepackage{bbm}

\usepackage{amsthm}
\usepackage[utf8]{inputenc}
\theoremstyle{plain}
\newtheorem{theorem}{Theorem}
\newtheorem{lemma}{Lemma}
\theoremstyle{definition}
\newtheorem{definition}{Definition}
\newtheorem{example}{Example}
\theoremstyle{remark}

\newcommand{\blue}[1]{{{\color{blue} #1}}}

\newcommand{\teal}[1]{{{\color{teal} #1}}}
\newcommand{\purple}[1]{{{\color{purple} #1}}}

\usepackage{listings}
\usepackage{xcolor}

\definecolor{codegreen}{rgb}{0,0.6,0}
\definecolor{codegray}{rgb}{0.5,0.5,0.5}
\definecolor{codepurple}{rgb}{0.58,0,0.82}
\definecolor{backcolour}{rgb}{0.95,0.95,0.92}

\lstdefinestyle{mystyle}{
    backgroundcolor=\color{backcolour},   
    commentstyle=\color{codegreen},
    keywordstyle=\color{magenta},
    numberstyle=\tiny\color{codegray},
    stringstyle=\color{codepurple},
    basicstyle=\ttfamily\footnotesize,
    breakatwhitespace=false,         
    breaklines=true,                 
    captionpos=b,                    
    keepspaces=true,                 
    numbers=left,                     
    numbersep=5pt,                  
    showspaces=false,                
    showstringspaces=false,
    showtabs=false,                  
    tabsize=2
}

\usepackage{pifont}
\usepackage{footnote}
\makesavenoteenv{tabular}
\makesavenoteenv{table}

\title{Scheduling Multi-Segment Tasks on Preemptive CPU--Accelerator Platforms under EDF}

\author{
    \IEEEauthorblockN{
        Yidi Wang\IEEEauthorrefmark{1}, 
        Yezhou Zhang\IEEEauthorrefmark{3},
        Hyunjong Choi\IEEEauthorrefmark{2}
    }
    \IEEEauthorblockA{\IEEEauthorrefmark{1}Santa Clara University}
    \IEEEauthorblockA{\IEEEauthorrefmark{2}San Diego State University}
    \IEEEauthorblockA{\IEEEauthorrefmark{3}University of California, Riverside}
    
    \IEEEauthorblockA{yidi.wang@scu.edu, yzhan823@ucr.edu, hyunjong.choi@sdsu.edu}
}

\begin{document}
\pagestyle{plain}
\pagenumbering{arabic}

\maketitle

\begin{abstract}
Real-time tasks on heterogeneous platforms consisting of multiple CPUs and hardware accelerators are conventionally analyzed by treating accelerator segments as self-suspension intervals, ignoring inter-task contention and incurring significant analytical pessimism. Yet recent advances have made preemptive accelerator execution practical, opening the door to a fundamentally different analysis. 
In this paper, we consider periodic tasks partitioned across CPU cores and sharing one preemptive hardware accelerator (HA). Building on deadline decomposition, per-segment virtual deadlines and fixed release guards enforce precedence and shape resource demand. These assignments also affect accelerator preemption overhead, coupling deadline assignment with schedulability analysis. We develop a sufficient schedulability test that combines offset-aware demand analysis with bounds on assignment-dependent accelerator preemption overhead and non-preemptive blocking. An iterative linear-programming heuristic searches for virtual deadlines using a max-min normalized resource-slack objective, with every accepted assignment checked by the schedulability test. 
Synthetic experiments show schedulability gains of up to $49\%$ ($8.5\%$ on average) over the best of the suspension-based, fixed-priority, and distributed deadline-assignment baselines, and quantify the trade-off between refinement rounds and analysis cost. An implementation and case study on NVIDIA Jetson using a modified preemptive-EDF GPU driver demonstrate practical feasibility, where LP-SB accepts a taskset that the proportional and equal-slack assignments reject and avoids all the accelerator preemptions they incur.
\end{abstract}

\section{Introduction}

Modern real-time systems increasingly rely on heterogeneous platforms where tasks offload computation to specialized hardware accelerators (HAs) such as GPUs, NPUs, or data copy engines. A typical real-time task on such a platform executes as an alternating sequence of segments across different processors: a CPU segment prepares input data, parallel computation is then performed on the accelerator, and a subsequent CPU segment processes the results. Guaranteeing end-to-end deadline\footnote{The end-to-end deadline is the relative deadline of the monolithic segmented task.} satisfaction for such multi-segment tasks requires a scheduling framework that accounts for the execution demands on \emph{every} processor the task touches, as well as the inter-segment dependencies that constrain when each segment can begin.

Accelerator execution is commonly modeled as self-suspension from the CPU's perspective~\cite{chen2019many}.
This model supports established suspension-aware schedulability tests~\cite{schonberger2018schedulability,nelissen2015timing,huang2016self,gunzel2022edf,gunzel2025requirement}.
For CPU--HA frameworks, this approach derives suspension bounds that cover accelerator execution and contention~\cite{xu2022shape,wang2024gcaps}, then uses these bounds to account for the delay before CPU execution resumes. 
In this abstraction, the accelerator is analyzed only as a source of delay for each task. When the accelerator is shared, contention from other tasks is absorbed into each suspension bound, so the bound grows with their accelerator load, rather than being checked as aggregate demand on the accelerator itself.

Preemptive accelerators enable a different view, in which the HA is scheduled as a resource in its own right rather than hidden behind suspension bounds in the CPU analysis.
Recent hardware and software advances have made GPU preemption practical on commodity platforms~\cite{zhou2015gpes,wu2017flep,park2015chimera,han2022reef,fan2025gpreempt,capodieci2018deadline,wang2024gcaps,bakita2025work}, and related mechanisms have been explored for other accelerator classes~\cite{lee2021dataflow,rossi2018preemption}.
With preemption, each CPU core and the HA can be scheduled as a separate preemptive EDF resource, motivated by the optimality of EDF for independent jobs on a preemptive uniprocessor when scheduling overhead is ignored~\cite{dertouzos1974control}.
Each segment then contributes demand directly to the resource on which it executes, and accelerator contention is analyzed on the HA itself.

Scheduling segments on separate resources requires coordination so that each segment completes early enough for its successors.
Distributed scheduling provides an established foundation for this coordination~\cite{dinatale1994dynamic,serreli2010dbf}. Each end-to-end deadline is split into local deadlines. Fixed release offsets then enforce precedence, which permits separate EDF demand analysis on each resource.
In a CPU--HA platform, the resources are also asymmetric. All CPU cores share one HA, so the HA load grows with the number of cores while the load of each core does not. Rules that split each deadline by the task's own execution times (e.g., proportional or equal slack~\cite{kao1997deadline}) therefore leave the CPUs with slack while the HA is overloaded. Load-aware assignments for distributed systems~\cite{hong2015local,peng2016milp} address this imbalance. 
However, on a preemptive HA, local deadlines also determine how the execution windows of different tasks overlap, and hence how often HA segments are preempted. Since each preemption consumes HA time, the deadline assignment changes the very demand that the analysis must bound.
Existing assignments do not capture this coupling between deadline assignment and schedulability analysis.
This motivates the following research question:

\noindent\textbf{Research Question.}
\emph{How can coordinated EDF scheduling of CPU and HA segments guarantee end-to-end deadlines while accounting for segment dependencies, resource contention, and accelerator preemption overhead?}


This paper presents an approach which coordinates execution under EDF across different preemptive resources through per-segment virtual deadlines and their induced release guards, instead of treating the accelerator as a self-suspension black box. These assignments shape both resource demand and accelerator preemption overhead, whose coupling guides the analysis and assignment procedure.

We assess the approach through synthetic schedulability and analysis-cost experiments, complemented by an implementation and case study on NVIDIA Jetson.

\noindent\textbf{Contributions.} In summary, this paper makes the following contributions:
\begin{itemize}[leftmargin=*]
    \item We develop an offset-aware demand bound analysis that incorporates assignment-dependent accelerator preemption overhead and non-preemptive blocking, providing sufficient conditions for end-to-end deadline satisfaction.

    \item We develop an iterative LP heuristic for virtual deadline assignment. Its max-min objective on normalized resource slack shifts deadline budget toward the bottleneck resource (e.g., from lightly loaded CPU cores to the shared HA). Every accepted assignment is verified by the exact schedulability test.
    \item We compare the approach against suspension-based, fixed-priority, and distributed deadline-assignment baselines.
    We also implement it on NVIDIA Jetson Xavier NX, with segment-level preemptive EDF enabled on the GPU based on \texttt{SCHED\_DEADLINE} and GCAPS~\cite{wang2024gcaps}. In the case study, the measured driver costs stay within the overhead assumed by the analysis.
\end{itemize}

In the rest of the paper, we will introduce the system model and related works in \S\ref{sec:system_model} and \S\ref{sec:related_work} respectively. Then \S\ref{sec:approach} shows our proposed solution and analysis. Finally, in \S\ref{sec:evaluation}, we evaluate the proposed approach in real-time performance and demonstrate the practical effectiveness on the real embedded GPU platform.


\section{System Model}\label{sec:system_model}

\smallskip\noindent\textbf{System Model. }
We consider a system aiming to schedule a taskset $\Gamma=\{\tau_{1},\tau_{2},...,\tau_{n}\}$ consisting of $n$ periodic tasks (processes) with constrained deadlines.\footnote{We assume tasks are processes and use them interchangeably in this paper.} 
The hardware is a heterogeneous platform with $M$ CPU cores and one shared hardware accelerator (HA) operating under preemptive EDF scheduling. We assume partitioned multiprocessor scheduling for the CPUs, meaning that each task is pre-allocated to a specific CPU core with no runtime migration, while the HA acts as a globally shared resource accessible by all tasks. During the execution of HA segments, the process can self-suspend on the CPU. However, different processes cannot use the HA at the same time.

\smallskip\noindent\textbf{Task Model. }
The execution of a task is an alternating sequence of CPU segments and HA segments. 
A \textit{periodic} task $\tau_i$ can be characterized as follows:
\begin{equation*}
    \tau_i := (T_i, D_i, \eta^c_i, \eta^a_i, \mathcal{S}_i, \Phi_i)
\end{equation*}

\begin{itemize}[leftmargin=*]
    \item $T_i$: the period time of each job of $\tau_i$.
    \item $D_i$: the relative deadline of each job of $\tau_i$, assumed to be smaller than or equal to the period, i.e., $D_i \le T_i$.
    \item $\eta^c_i$: the number of CPU segments in each job of task $\tau_i$.
    \item $\eta^a_i$: the number of accelerator segments in each job of task $\tau_i$; if $\tau_i$ does not use the accelerator, $\eta^a_i=0$.
    \item $\mathcal{S}_{i}$: the ordered sequence of segments $\{S_{i,1}, S_{i,2}, \dots, S_{i,\eta_i}\}$ that make up the task, where $\eta_i = \eta^c_i + \eta^a_i$ represents the total number of segments in $\tau_i$.
    \item $\Phi_i$: the release offset of $\tau_i$.
\end{itemize}

\smallskip\noindent\textbf{Segment Model. }
To accurately capture the scheduling dynamics and temporal isolation between the CPU and HA, in this paper, we move away from standard suspension-based models. We model the execution of a task as a strictly ordered sequence of non-overlapping segments. Let the $k$-th segment of task $\tau_i$ be denoted as $S_{i,k}$. Each segment $S_{i,k}$ is characterized by the following parameters:
\begin{itemize}[leftmargin=*]
   \item $C_{i,k}$: the worst-case execution time of segment $S_{i,k}$.
   \item $\rho_{i,k}$: the designated hardware resource on which $S_{i,k}$ is to execute, where $\rho_{i,k} \in \{\text{CPU}_{1}, \cdots, \text{CPU}_{M},\allowbreak \text{HA}\}$.
\end{itemize}

For HA segments, we also define a derived quantity $A_i = \sum_{k:\,\rho_{i,k}=\mathit{HA}} C_{i,k}$, as the total accelerator execution time of task $\tau_i$. An HA segment (i.e., $\rho_{i,k}=$HA) typically involves host-side management (such as API calls and kernel launches) alongside the actual device-side execution. We further decompose its execution time into two components:
\begin{itemize}[leftmargin=*]
    \item $C^m_{i,k}$: the host-side CPU operations within the accelerator-using segment.
    \item $C^e_{i,k}$: the accelerator workload within $S_{i,k}$ that requires no CPU intervention.
\end{itemize}



\section{Related Work}
\label{sec:related_work}

\noindent\textbf{Preemption on accelerators.} 
A separate line of work enables accelerator preemption, primarily on GPUs.
Capodieci et al.~\cite{capodieci2018deadline} use NVIDIA hardware preemption in a hypervisor-based EDF prototype scheduling GPU work across virtual machines.
At the software level, GPES~\cite{zhou2015gpes} introduces preemption points through kernel slicing, FLEP~\cite{wu2017flep} transforms kernels into preemptable forms, and Chimera~\cite{park2015chimera} combines context-switch, drain, and flush strategies.
REEF~\cite{han2022reef} provides reset-based preemption for idempotent DNN inference, while GPreempt~\cite{fan2025gpreempt} uses a switch-based mechanism.
Closest to our setting, GCAPS~\cite{wang2024gcaps} provides driver-level GPU preemption on Tegra while honoring CPU task priorities.
Bakita et al.~\cite{bakita2025work} run the scheduler itself on the GPU, using thread-block-boundary preemption for the scheduler and instruction-level preemption for tasks.

Beyond GPUs, V10~\cite{xue2023v10} and Lee et al.~\cite{lee2021dataflow} provide operator-level preemption and fine-grained spatial multitasking on systolic-array NPUs, respectively.
Rossi et al.~\cite{rossi2018preemption} and Rodriguez-Canal et al.~\cite{rodriguez2023task} support preemptible FPGA reconfiguration, while XSched~\cite{shen2025xsched} unifies preemption across GPUs, NPUs, ASICs, and FPGAs.

\noindent\textbf{Distributed scheduling and deadline decomposition.}
Deadline decomposition has long been used to coordinate distributed real-time task chains.
Deadline slicing~\cite{dinatale1994dynamic} and classical subtask deadline-assignment rules~\cite{kao1997deadline} underpin our PD, EQS, and ED baselines.
Serreli et al.~\cite{serreli2009deadline} proposed ORDER, our distributed assignment baseline, which determines local deadlines through execution-cost ordering and optimized per-resource demand bounds.
Their subsequent work~\cite{serreli2010dbf} established per-resource DBF interfaces for periodic and sporadic pipelines coordinated by fixed release offsets.
Related offset-aware EDF analyses capture timing dependencies through response-time and demand-bound formulations~\cite{palencia2003offset,rahni2008feasibility}.

Beyond these baseline heuristics, Rivas et al.~\cite{rivas2015deadline} optimized distributed EDF deadline assignment, and Hong et al.~\cite{hong2015local} maximized minimum local sub-job slack.
Peng et al. developed MILP-based deadline selection for distributed flows~\cite{peng2016milp} and iterative LP parameter assignment guided by demand approximations for generalized multiframe tasks~\cite{peng2019fast}.
Our work builds on these techniques for periodic CPU--accelerator chains, accounting for how deadline assignments change accelerator preemption overhead and incorporating this coupling into both schedulability analysis and virtual deadline search.

\noindent\textbf{Dynamic Suspension Model.}
The dynamic self-suspension model treats jobs as alternating computation and suspension intervals, bounding only the total suspension time per job by~$S_i$. It supports analysis of accelerator offloading, locking, and I/O blocking with limited knowledge of the suspending resource~\cite{chen2019many}.
Under preemptive fixed-priority scheduling, response-time analyses~\cite{nelissen2015timing,huang2016self} have been extended by unifying~\cite{chen2016unifying} and limited-preemption~\cite{srinivasan2024response} approaches.
Under EDF, Liu and Anderson~\cite{liu2013suspension} analyze global multiprocessor scheduling, G\"unzel et al.~\cite{gunzel2020suspension} develop a suspension-aware uniprocessor DBF test, and Aromolo et al.~\cite{aromolo2022response} provide a response-time analysis for the same setting.
Further approaches include EDF-Like~\cite{gunzel2022edf} and requirement-based~\cite{gunzel2025requirement} tests.
When applied to accelerator offloading, these analyses represent accelerator execution and contention through suspension bounds; schedulability on the shared accelerator requires separate analysis.

\noindent\textbf{Segmented Suspension Model.} 
The segmented self-suspension model strengthens the dynamic abstraction by exposing each job's interior structure: a task is a fixed sequence of computation segments separated by suspensions, each with its own bounded WCET.
The richer task description enables tighter analyses than the dynamic model. Sch\"onberger et al.~\cite{schonberger2018schedulability} establish a workload-function-based fixed-priority schedulability test together with a matching priority assignment, and Nelissen et al.~\cite{nelissen2015timing} formulate the exact response time of a single suspension region as a MILP.

The same model underlies most CPU--GPU scheduling work. STGM~\cite{saha2019stgm} and RTGPU~\cite{zou2023rtgpu} schedule segmented GPU-using tasks with spatial GPU partitioning; SHAPE~\cite{xu2022shape} extends segmented FP analysis to multi-CPU+many-PE platforms; MATCH~\cite{ni2025match} adds analysis for multiple parallel data copies; locking-protocol variants treat the GPU as a mutually exclusive shared resource by adapting multiprocessor synchronization such as MPCP and its self-suspension extensions~\cite{lakshmanan2009coordinated,patel2018analytical}. 
Lin et al.~\cite{lin2023scheduling} eliminate timing anomalies in periodic segmented self-suspending tasks through segment release-time enforcement or priority modification; our focus is on explicitly analyzing shared-accelerator EDF demand and assignment-dependent preemption overhead.


\section{Coordinated EDF Scheduling}
\label{sec:approach}

We propose an offset-driven virtual deadline scheduling framework that combines resource-wise decomposition, virtual-deadline assignment, and guarded segment releases.
The framework decomposes each task into segments scheduled by independent preemptive EDF schedulers on the CPU cores and the shared HA, using offsets and per-segment virtual deadlines to coordinate their execution.
Schedulability is then checked separately on each resource by accounting for execution demand, assignment-dependent HA preemption overhead, and non-preemptive blocking.

\subsection{Motivation}\label{subsec:motivation}

\begin{example}[Motivational Example]
\label{example:motivation}
To illustrate the limitations of standard global preemptive EDF on heterogeneous platforms, consider a simple task set of two multi-segment tasks listed in Table.~\ref{tab:example1}. Under naive global EDF (Fig.~\ref{fig:example1_naive}), segments are scheduled based strictly on their absolute task deadlines. Because $\tau_2$ has an earlier deadline ($15 < 20$), the CPU scheduler prioritizes its lengthy initial segment. Consequently, $\tau_1$ is blocked from releasing $S_{1,2}$ until $t=11$. This forced serialization fails to exploit the available CPU--HA parallelism during the first 9 time units, inevitably causing $\tau_1$ to finish at $t=25$ and miss its deadline.

\begin{table}[]
\small
\caption{Taskset used in example~\ref{example:motivation}}\label{tab:example1}
\begin{tabular}{llll}
\hline
Task              & Segments                                     & D=T & $\Phi_i$ \\ \hline
$\tau_1$ (orange) & $C_{1,1}=2$, $C_{1,2}=12$ (HA), $C_{1,3}=2$ & 20  & 0      \\
$\tau_2$ (blue)   & $C_{2,1}=8$,  $C_{2,2}=1$ (HA), $C_{2,3}=1$ & 15  & 0      \\ \hline
\end{tabular}
\end{table}

\begin{figure}
    \centering
    \begin{subfigure}[b]{\linewidth}
    \centering
    \vspace{-1\baselineskip}
        \includegraphics[width=0.9\linewidth]{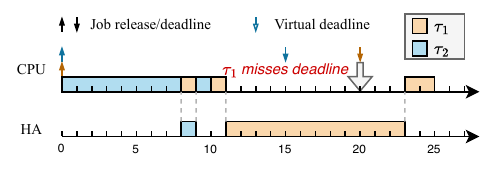}
        \vspace{-1\baselineskip}\caption{Naive global EDF}
        \label{fig:example1_naive}
    \end{subfigure}
    \begin{subfigure}[b]{\linewidth}
    \centering
        \includegraphics[width=0.9\linewidth]{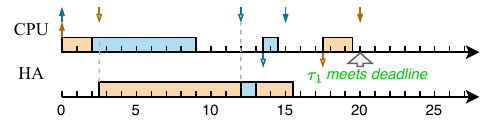}
        \vspace{-1\baselineskip}\caption{Offset-driven virtual deadline scheduling}
        \label{fig:example1_prop}
    \end{subfigure}
\caption{Schedule of example~\ref{example:motivation}, assuming partitioned scheduling with no preemption cost and no $C^m_{i,k}$.}
\label{fig:example1}
\end{figure}

\end{example}

Motivated by the above example, the fundamental question we need to answer in the remaining of the paper is:
\emph{Given a task set $\Gamma$ on a preemptive CPU + preemptive hardware accelerator (HA) platform, can all end-to-end deadlines be met under EDF?} 

However, applying naive EDF independently on each preemptive resource does not solve this problem. Each resource-local scheduler sees only the task's global deadline $D_i$, which conflates the urgency of all segments: a task with a late deadline but heavy on the accelerator gets deprioritized on the CPU, starving the accelerator of work. Besides, the preemptions on accelerators incur substantial overhead, and naive EDF offers no mechanism to control when accelerator segments from different tasks overlap in time.
therefore, per-resource analysis in isolation is insufficient.


\subsection{Offset-Driven Virtual Deadline Scheduling}\label{subsec:problem_overview}
Instead of treating a task as a monolithic entity governed solely by $D_i$, we decouple the scheduling of its constituent segments. We model the system as a set of independent, resource-local preemptive EDF schedulers, i.e. one for each CPU core and one for the shared HA in this paper. These schedulers coordinate by passing precedence constraints to each other in the form of release guards. Specifically, for every segment $S_{i,k}$ in a task's sequence $\mathcal{S}_i$, we assign a relative virtual deadline $v_{i,k}$. This parameter serves a dual purpose:
\begin{itemize}[leftmargin=*]
    \item Local Deadline: It defines the local absolute deadline used by the EDF scheduler on the assigned resource $\rho_{i,k}$ to prioritize the segment.
    \item Release Guard: It dictates the earliest release time for the subsequent segment $S_{i,k+1}$ on its respective resource.
\end{itemize}

Now let's go back to example~\ref{example:motivation}. Fig.~\ref{fig:example1_prop} demonstrates the core idea of our approach: we assign intermediate virtual deadlines $v_{i,k}$ to each segment $k$. In this example, the virtual deadlines are proportionally assigned to each $C_{i,k}$, e.g.\ $v_{1,1}= D_1 \cdot C_{1,1}/(C_{1,1}+C_{1,2}+C_{1,3}) = 2.5$. Forcing $\tau_1$'s initial CPU segment to finish by $t=2.5$ acts as an early release guard, allowing $\tau_1$ to dispatch $S_{1,2}$ to the HA at $t=2.5$ while the CPU concurrently processes $S_{2,1}$. When $\tau_2$'s HA segment is later released at $t=12$, it preempts $\tau_1$ on the HA due to its tighter virtual deadline, briefly executes, and returns to the CPU, allowing $\tau_1$ to resume on the HA. By decoupling segment scheduling from global task deadlines, the virtual execution windows actively shape the system's demand, safely overlapping computation and ensuring all tasks meet their deadlines.

By strategically assigning these virtual deadlines, we can actively shape the demand on the HA. Instead of allowing tasks to flood the HA immediately after completing their CPU segments, the release guards hold them back or push them forward. This allows us to enforce temporal isolation, minimizing destructive preemptions on the HA while mathematically guaranteeing that the sum of the virtual deadlines respects the task's global deadline $D_i$.

The remainder of \S\ref{sec:approach} answers two coupled questions: \emph{how do we test schedulability for a given $\mathcal{V}$ (\S\ref{subsec:sched_test}), and how do we choose $\mathcal{V}$ to make the test pass (\S\ref{subsec:vd_assignment})?}

%
\begin{table}[]
\caption{Key notations}\label{tab:notations}
\centering
\footnotesize
\renewcommand{\arraystretch}{1.25}
\begin{tabular}{ll}
\hline
\rowcolor[HTML]{EFEFEF}
\textbf{Symbol} & \textbf{Definition} \\ \hline
$T_i$                 & Period of task $\tau_i$ ($D_i\!\le\!T_i$ assumed). \\
\hline
$\eta_i$, $\eta^a_i$  & Total / accelerator-using segments per job of $\tau_i$. \\
\hline
$A_i$ & Total HA execution of $\tau_i$:
        $\sum_{k:\,\rho_{i,k}=\mathit{HA}} C_{i,k}$. \\
\hline
$C_{i,k}$             & WCET of segment $S_{i,k}$ ($k$-th segment of $\tau_i$). \\
\hline
$\rho_{i,k}$ & \shortstack[l]{Resource assigned to $S_{i,k}$:\\
               $\rho_{i,k}\in\{\text{CPU}_1,\dots,\text{CPU}_M,\mathit{HA}\}$.} \\
\hline
$C^m_{i,k}$, $C^e_{i,k}$ & Host-/device-side execution within an HA segment. \\
\hline
$\mathcal{V},\,v_{i,k}$ & VD assignment; per-segment virtual deadline. \\
\hline
$\Phi_{i,k}$ & Release offset of $S_{i,k}$:
               $\Phi_{i,k}=\sum_{j<k}v_{i,j}$. \\
\hline
$W_{i,k}(n)$          & Virtual exec. window of the $n$-th job of
                        $S_{i,k}$ (Eq.~\ref{eq:virtual_window}). \\
\hline
$\Delta_{cost}$       & Wall-clock cost of one HA dispatch\footnote{We use the model in~\cite{wang2024gcaps}, where $\alpha$: software path; $\theta$: HA context switch.}:
                        $\Delta_{cost}\!=\!\alpha\!+\!\theta$. \\
\hline
$C^{m*}_{i,k}$        & Inflated host-side cost:
                        $C^m_{i,k}\!+\!2\alpha$ (Eq.~\ref{eq:inflated-cm}). \\
\hline
$\Omega_R(t_0,t,\mathcal{V})$ &
    \shortstack[l]{Preemption overhead on resource $R$ in \\
    $[t_0,t_0+t)$.} \\
\hline
$B_R$                     & Non-preemptive blocking on resource $R$
                            (Eq.~\ref{eq:blocking}). \\
\hline
$\lambda_R(t_0,t)$            & Norm. slack of resource $R$ in $[t_0,t_0+t)$
                            (Eq.~\ref{eq:normalized_slack}). \\
\hline
$\mathcal{F}$             & LP objective:
                            $\min_R \min_{(t_0,t)} \lambda_R(t_0,t)$ (Eq.~\ref{eq:lp-obj}). \\
\hline
\end{tabular}
\end{table}

\subsection{Virtual Execution Windows and Conditions}
\label{subsec:vd_conditions}

Given a set of multi-segment tasks $\Gamma=\{\tau_1, \tau_2, ...,\tau_n\}$, we assign a set of \textit{virtual deadlines} $\mathcal{V} = \{ v_{i,k} \}$ to every segment $S_{i,k}$ of every task $\tau_i$, where:
\begin{equation*}
\small
    \mathcal{V} = \{ v_{i,k} \in \mathbb{R}^+ \mid \forall \tau_i \in \Gamma, \: 1 \le k \le \eta_i \}
\end{equation*}
The virtual deadline assignment dictates the release offset $\Phi_{i,k}$ for segment $S_{i,k}$, which is the cumulative sum of the virtual deadlines of all its preceding segments:
\begin{equation*}
\small
    \Phi_{i,k} = \sum_{j=1}^{k-1} v_{i,j} + \Phi_{i,1} 
\end{equation*}

Using the release offset and the assigned virtual deadline, we constrain the execution of the $n$-th job instance of segment $S_{i,k}$ to a strictly bounded interval. This Virtual Execution Window is defined as:
\begin{equation}\small
W_{i,k}(n)=[n\cdot T_{i}+\Phi_{i,k}, n\cdot T_{i}+\Phi_{i,k}+v_{i,k}),
\label{eq:virtual_window}
\end{equation}

\noindent
assuming all preceding segments $S_{i,1},\ldots,S_{i,k-1}$ have completed within their own virtual windows.
To guarantee system safety and efficiency, the assigned set $\mathcal{V}$ must satisfy the following conditions:
\begin{itemize}[leftmargin=*]
    \item \textbf{C1.} End-to-End Deadline Satisfaction: $\sum_{k=1}^{\eta_i} v_{i,k} \le D_{i}$ for every task.
    \item \textbf{C2.} Schedulability Condition: For every hardware resource, the total execution demand from the virtual execution windows, plus any context-switching overhead, must not exceed the available time supply.
    \item \textbf{C3.} Temporal Isolation: Preemption overhead on the shared HA is minimized by limiting the overlap of virtual execution windows of HA-assigned segments from distinct tasks\footnote{C3 is a soft objective but not as a hard constraint: fewer temporal overlaps among HA windows means fewer preemptive arrivals (Def.~\ref{def:preemptive-arrival}) and thus less overhead in $\Omega_{HA}(t_0,t,V)$.}.
    \item \textbf{C4.} Segment Feasibility: $v_{i,k} \geq C^*_{i,k}$ for each segment, where $C^*_{i,k}$ includes the inflated execution time (defined later in Eq.~\eqref{eq:inflated-cm}) for HA-using segments (\S\ref{subsec:sched_test}).
\end{itemize}

\subsection{Schedulability Test}
\label{subsec:sched_test}

Given an assignment $\mathcal{V}$ that satisfies C1, we now formalize a sufficient schedulability condition for meeting all end-to-end deadlines.
\begin{theorem}[Schedulability]\label{thm:sound}
If $\mathcal{V}$ satisfies C1 and the following condition holds, then every job of every task meets its end-to-end deadline:
\begin{equation}\label{eq:exact_dbf}
\small
\begin{aligned}
    &\mathit{DBF}_{R}(t_0,t,\mathcal{V}) + \Omega_R(t_0,t,\mathcal{V}) + B_R \;\le\; t,\\
    &\forall R \in \{CPU_1,\dots,CPU_M,HA\},\ \forall\, t_0\ge 0,\ \forall\, t>0,\\
    &  \text{ with } \mathit{DBF}_{R}(t_0,t,\mathcal{V})>0 .
\end{aligned}
\end{equation}
\end{theorem}
Here, $t_0$ is the start of the interval and $t$ is its length.
The three terms on the left are execution demand, preemption overhead, and non-preemptive blocking.
We explain these terms below and prove the theorem at the end of \S\ref{subsec:sched_test}.

\noindent\textbf{Offset-based demand bound function.}
For a resource $R \in \{\text{CPU}_{1},\dots,\text{CPU}_{M},\text{HA}\}$, only segments mapped to $R$ ($\rho_{i,k}=R$) generate demand. The DBF on $R$ over an arbitrary interval $[t_0, t_0+t)$ is the cumulative execution time of all such segments whose virtual execution windows lie entirely within that interval:
\begin{equation}\label{eq:dbf}
\small
\begin{aligned}
    &\mathit{DBF}_{R}(t_0,t,\mathcal{V}) = \!\!\sum_{(i,k): \rho_{i,k}=R}\!\! C_{i,k} \cdot \\
    & \max\!\left(0, \left\lfloor\frac{t_0+t-\Phi_{i,k}-v_{i,k}}{T_i}\right\rfloor - \max\!\left(0,\left\lceil\frac{t_0-\Phi_{i,k}}{T_i}\right\rceil\right) + 1\right)\! .
\end{aligned}
\end{equation}
The floor term gives the last job index allowed by the deadline limit $t_0+t$.
The ceiling term gives the first job index allowed by the release limit $t_0$.
The inner $\max$ prevents this first index from being negative, since jobs are indexed from zero.
The difference between the last and first indices, plus one, counts the jobs that satisfy both limits.
The outer $\max$ makes this count zero when no job satisfies both limits.
Multiplying the count by $C_{i,k}$ gives the execution demand of these jobs.
Setting $t_0=0$ gives the one-argument form, $\mathit{DBF}_{R}(t,\mathcal{V})=\mathit{DBF}_{R}(0,t,\mathcal{V})$.



\noindent\textbf{Dispatch cost.}
Each HA segment is dispatched by two calls on its CPU, one before it starts (request) and one after it completes (completion). Each call takes at most $\alpha$ units of CPU time. The device-side context switch takes at most $\theta$ and does not consume CPU time. We denote the cost of one dispatch by $\Delta_{cost}=\alpha+\theta$\footnote{Our $\alpha\!+\!\theta$ split corresponds to the GCAPS runlist-update delay $\varepsilon$~\cite{wang2024gcaps}, which GCAPS charges entirely as non-preemptive CPU blocking. By placing $\alpha$ on the CPU and $\theta$ on the HA (where it is absorbed by Lemma~\ref{lem:tight-overhead}), we obtain a tighter per-segment CPU inflation without losing correctness on the HA side.}. 
The host work $C^m_{i,h}$ of an HA segment $S_{i,h}$ is split between its request and completion in an unknown way. Hence, we charge the full $C^m_{i,h}+\alpha$ to each adjacent CPU window. The execution charged to window $k$ is
\begin{equation}\label{eq:inflated-cm}\small
C^{*}_{i,k}=
\begin{cases}
C_{i,k}+\sum_{h\in\mathcal{A}_{i,k}}\bigl(C^m_{i,h}+\alpha\bigr), & S_{i,k}\text{ on a CPU},\\
C^e_{i,k}, & S_{i,k}\text{ on the HA},
\end{cases}
\end{equation}
where $\mathcal{A}_{i,k}$ is the set of HA segments adjacent to $S_{i,k}$. The DBF in Eq.~\eqref{eq:dbf} uses $C^{*}_{i,k}$ in place of $C_{i,k}$.


\noindent\textbf{Non-preemptive blocking.}
An atomic dispatch operation can delay a segment with an earlier virtual deadline.
The term $B_R$ bounds this initial delay from work outside the demand counted in the interval, on Resource $R$.
The CPU software operation takes at most $\alpha$, and an HA context-switch operation takes at most $\Delta_{cost}$.
Thus, we use
\begin{equation}\label{eq:blocking}\small
\begin{aligned}
&B_{CPU_m} = \alpha\ \text{(0 if no HA-using task on $CPU_m$)},\\
&B_{HA} = \Delta_{cost}.
\end{aligned}
\end{equation}



\noindent\textbf{Preemption overhead.} 
A preemption on the HA costs state saving and memory swapping, which is non-trivial~\cite{wang2024gcaps,capodieci2018deadline}. 
We charge $2\Delta_{cost}$ per HA preemption (one context switch out and one back in):
\begin{equation}\label{eq:omega}\small
\Omega_R(t_0,t,\mathcal{V})=
\begin{cases}
0, & R=CPU_m,\\
2\Delta_{cost}\cdot N_{HA}(t_0,t,\mathcal{V}), & R=HA,
\end{cases}
\end{equation}
where $N_{HA}(t_0,t,\mathcal{V})$ bounds the number of HA preemptions in $[t_0,t_0+t)$. 
Under EDF, an arriving HA job can preempt only an unfinished HA
job with a later virtual deadline.
Ties in absolute virtual deadlines are broken arbitrarily, but an arriving job never preempts a job with an equal deadline.\footnote{Both \texttt{SCHED\_DEADLINE} and our driver follow this rule, which is why Def.~\ref{def:preemptive-arrival} uses a strict inequality.} 
For an HA job $j$, let $r(j)$ be its release time and $d(j)$ its absolute virtual deadline.

\begin{definition}[Preemptive Arrival]\label{def:preemptive-arrival}

An HA job $j$ is a \emph{preemptive arrival} if there exists an HA job $j'$ of another task such that $r(j') \le r(j)$ and $d(j') > d(j)$. 
\end{definition}

In other words, the virtual execution window of $j$ lies inside that of $j'$, so $j$ may preempt $j'$ under EDF.

A preemptive arrival can preempt only if HA work remains unfinished when it is released. Hence, we exclude a preemptive arrival $j$ from the count if we can show that no HA work remains just before $r(j)$. 
For this check only, each HA job $i$ gets the auxiliary cost $E_i=C^e_i+2\Delta_{cost} \cdot p_i$, where $p_i=1$ if $i$ is a preemptive arrival and $p_i=0$ otherwise. We assume that each preemption causes at most $2\Delta_{cost}$ of HA service loss, and that all other service loss is at most $B_{HA}$ during each \emph{busy spell}, i.e., a maximal interval in which HA work remains unfinished. Let $\mathcal R$ be the HA release times, with the periodic pattern extended into the past. We compute
\[
\small
Q_j=\sup_{s\in\mathcal R,\; s<r(j)}
\Bigl(B_{HA}+\sum_{i:\,s\le r(i)<r(j)}E_i-\bigl(r(j)-s\bigr)\Bigr).
\]
For each earlier release $s$, the work released in $[s,r(j))$, plus $B_{HA}$, minus the elapsed time, bounds the work left at $r(j)$ if a busy spell started at $s$. If $Q_j\le 0$, no HA work remains, so $j$ has nothing to preempt and is excluded.

\begin{lemma}[Preemption Bound]\label{lem:tight-overhead}
Under the above service-loss assumptions, consider an EDF deadline busy window\footnote{An \emph{EDF deadline busy window} is the longest interval during which work due by that end time remains unfinished. Jobs with later deadlines cannot preempt this work.} $[t_0,t_0+t)$.
Count the preemptive arrivals released at or after $t_0$ and due at or before $t_0+t$.
Exclude any arrival $j$ with $Q_j\le 0$.
The preemption overhead is at most $2\Delta_{cost}$ times the remaining count.
\end{lemma}

For each interval tested by Eq.~\eqref{eq:exact_dbf}, we use this count multiplied by $2\Delta_{cost}$ as $\Omega_{HA}(t_0,t,\mathcal V)$.

\begin{proof}
Suppose HA work remains unfinished immediately before time $x$, and let $s$ be the start of its current busy spell.
The auxiliary costs cover execution and all possible preemptions, while $B_{HA}$ covers other service loss.
Subtracting the elapsed time therefore gives an upper bound on the remaining work.
Since the supremum includes this $s$, we have $Q_j>0$.
Thus, excluding arrivals with a zero bound cannot remove an actual preemptor.
Every actual preemptor satisfies Def.~\ref{def:preemptive-arrival} and has a positive remaining-work bound immediately before its release.
In an EDF deadline busy window, these preemptors are released within the window and due by its end.
Charging $2\Delta_{cost}$ per retained arrival covers each interruption and resumption; $B_{HA}$ covers initial blocking.
\end{proof}

With all the elements above, we can prove Theorem~\ref{thm:sound}.

\begin{proof}[Proof of Theorem~\ref{thm:sound}]
Consider the first missed virtual deadline $d^\star$, belonging to a segment job on resource $R$.
Every predecessor of a segment job due by $d^\star$ has an earlier deadline and therefore completes on time.
Thus, all segment jobs due by $d^\star$ are released at their assigned offsets.

Consider the EDF deadline busy window $[t_0,d^\star)$ on $R$.
All jobs on $R$ due by $d^\star$ that execute or remain unfinished in this window are released at or after $t_0$.
Their execution demand is bounded by $\mathit{DBF}_R(t_0,d^\star-t_0,\mathcal V)$.
Initial non-preemptive blocking is bounded by $B_R$.
On the HA, Lemma~\ref{lem:tight-overhead} bounds preemption overhead by $\Omega_{HA}$; CPU context-switch costs are already included in the DBF.
Since work remains unfinished at $d^\star$, execution demand and delays must exceed the available time $d^\star-t_0$.
This contradicts Eq.~\eqref{eq:exact_dbf}.
Hence every segment meets its virtual deadline.
By C1, the final virtual deadline of each job is no later than its end-to-end deadline, so all task deadlines are met.
\end{proof}

\subsection{Virtual Deadline (VD) Assignment}
\label{subsec:vd_assignment}

The schedulability condition (Eq.~\ref{eq:exact_dbf}) holds or fails depending on the chosen $\mathcal{V}$. We present four assignment strategies: a naive proportional baseline, two floor-respecting assignment, and an LP-based assignment.

\noindent\textbf{Proportional assignment.} 
The classical assignment distributes each task's deadline across its segments in proportion to their execution times~\cite{kao1997deadline,dinatale1994dynamic}:
\begin{equation}\label{eq:vddl_init}
\small
\begin{aligned}
    v^{(0)}_{i,k}=\frac{C_{i,k}}{\sum_j C_{i,j}} \cdot D_i.
\end{aligned}
\end{equation}
This assignment satisfies C1 by construction and serves as the trivial baseline. However, it does not account for asymmetry between computing resources: when one resource (e.g., the HA) is heavily loaded while another (e.g., a CPU core) has slack, proportional VDs leave that slack unused. This will be illustrated later in Example~\ref{example:stealing}.

\noindent\textbf{Initial assignments.}
The proportional assignment does not reserve time for blocking or preemption.
We therefore form two initial assignments by first reserving a budget $v^{\min}_{i,k}$ for each segment.
For a CPU segment on $CPU_m$, we set $v^{\min}_{i,k}=C^*_{i,k}+B_{CPU_m}$, where $C^*_{i,k}$ includes the host and dispatch work charged to that window.
For an HA segment, we set $v^{\min}_{i,k}=C^e_{i,k}+B_{HA}+2\Delta_{cost}$ to cover device execution, blocking, and one preemption.
We then divide the remaining slack time $s_i=D_i-\sum_j v^{\min}_{i,j}$ in the same proportions as Eq.~\eqref{eq:vddl_init}, or equally among the $\eta_i$ segments of task $\tau_i$:
\begin{equation}\label{eq:vddl_floor}
\small
\begin{aligned}
    v^{\text{prop}}_{i,k} &= v^{\min}_{i,k}+s_i \cdot v^{(0)}_{i,k}/{D_i},\\
    v^{\text{eq}}_{i,k} &= v^{\min}_{i,k}+s_i/\eta_i.
\end{aligned}
\end{equation}
If $S_i<0$, both assignments retain the proportional assignment of Eq.~\eqref{eq:vddl_init} for that task.


\begin{figure*}[h!]
\centering
\begin{subfigure}{0.31\linewidth}
    \includegraphics[width=\linewidth]{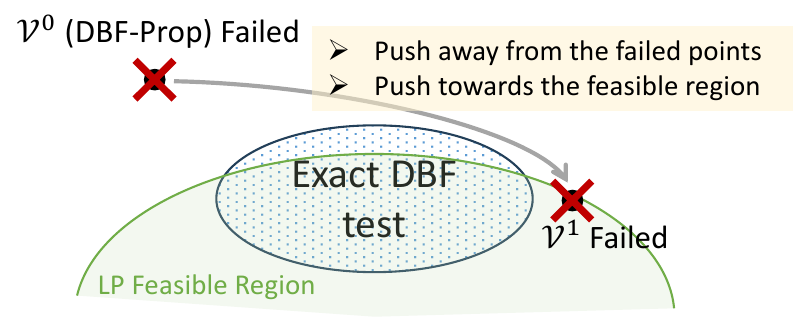}
    \caption{LP-SB failed iteration}
    \label{fig:lp-step1}
\end{subfigure}
\begin{subfigure}{0.31\linewidth}
    \includegraphics[width=\linewidth]{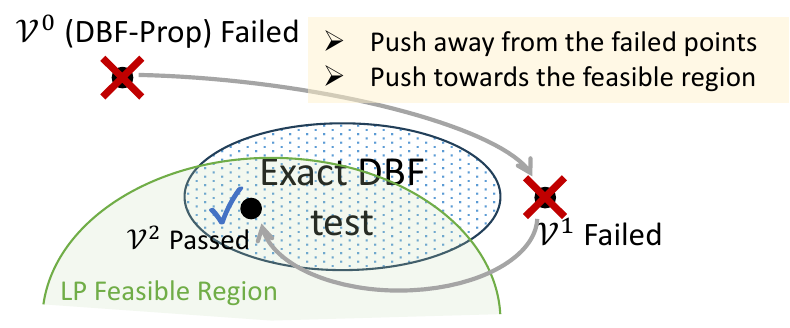}
    \caption{LP-SB success iteration}
    \label{fig:lp-step2}
\end{subfigure}
\begin{subfigure}{0.31\linewidth}
    \includegraphics[width=\linewidth]{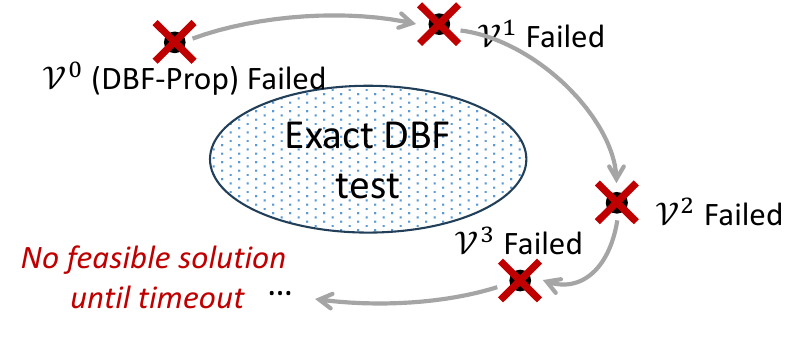}
    \caption{Potential results of feasibility-only LP}
    \label{fig:lp-obj0}
\end{subfigure}
\caption{LP-SB: how to approach a feasible result}\label{fig:LP_SB}
\end{figure*}

\noindent\textbf{LP-based assignment.} 
We formulate VD assignment as a linear program based on C1, C2, and C4.
C3 is not enforced as a constraint, since preemption overhead is accounted for by the term $\Omega_R(t_0,t)$ in C2.
For every segment $(i,k)$ and every checkpoint pair $(t_0,t)$, we introduce a nonnegative variable $u_{i,k,t_0,t}$ that upper-bounds its execution demand in $[t_0,t_0+t)$. 
Let $\phi_{i,k}(t_0)=\Phi_{i,k}$ if $t_0=0$, and $\phi_{i,k}(t_0)=0$ otherwise. 
The LP formulation is as follows:
\begin{equation}\label{eq:lp-feas}
\small
\begin{aligned}
& \text{Find }\mathcal{V},u\quad \text{s.t. }
 \sum_{k=1}^{\eta_i} v_{i,k} \le D_i, \quad
  v_{i,k} \ge C^e_{i,k}+C^{m*}_{i,k}, \\[-1pt]
& u_{i,k,t_0,t} \;\ge\; \tfrac{C_{i,k}}{T_i}\Bigl(t + T_i - v_{i,k} - \phi_{i,k}(t_0)\Bigr),\\
& \sum_{\substack{(i,k):\\\rho_{i,k}=R}}\!\!\!\! u_{i,k,t_0,t} \;+\; \Omega_R(t_0,t,\mathcal{V}) \;+\; B_R \;\le\; t, 
\forall R,\ \forall (t_0,t) \in \mathcal{T}.
\end{aligned}
\end{equation}
The first row enforces C1 and C4.
For an HA segment, we use the lower bound $C^e_{i,k}+C^{m*}_{i,k}$, where $C^e_{i,k}$ is the device execution time and $C^{m*}_{i,k}=C^m_{i,k}+2\alpha$ is the inflated host cost from Eq.~\eqref{eq:inflated-cm}.

The second row replaces the rounding terms in the DBF with a continuous upper bound on execution demand.
The release offset is subtracted only for intervals starting at zero; for $t_0>0$, the bound depends only on the interval length.
The last row corresponds to C2: on each resource $R$, the sum of the segment demand bounds, preemption overhead, and non-preemptive blocking must not exceed the interval length $t$.


However, solving the feasibility LP in Eq.~\eqref{eq:lp-feas} may not push the next iteration towards the feasible region. Fig.~\ref{fig:lp-obj0} illustrates this situation: it can repeatedly return candidates far from the feasible region and eventually fail the test in Eq.~\eqref{eq:exact_dbf}.

\noindent\textbf{Objective function for slack balancing (LP-SB).}
To guide the search toward a schedulable assignment, we add a slack-balancing objective to the LP.
We define the normalized slack ratio of resource $R$ over $[t_0,t_0+t)$:
\begin{equation}\label{eq:normalized_slack}
\small
\begin{aligned}
    \lambda_R(t_0,t)=\frac{t-\mathit{DBF}_{R}(t_0,t,\mathcal{V})-\Omega_R(t_0,t,\mathcal{V})-B_R}{t},
\end{aligned}
\end{equation}
where $\Omega_R(t_0,t)$ is the preemption overhead bound of Lemma~\ref{lem:tight-overhead} and $B_R$ is the non-preemptive blocking from Eq.~\eqref{eq:blocking}.
The schedulability condition holds on a resource when $\lambda_R(t_0,t)\ge 0$ for all intervals with positive demand.

We formulate the objective as a max-min optimization.
The inner minimization over $(t_0,t)$ finds the interval with the least normalized slack on each resource, and the outer minimization over $R$ identifies the system-wide bottleneck:
\begin{equation}\label{eq:lp-obj}
\small
\begin{aligned}
\max_{\mathcal{V},u}\quad
\left(\mathcal{F}:=\min_R\;\min_{(t_0,t)\in\mathcal{T}}\;\lambda_R(t_0,t)\right).
\end{aligned}
\end{equation}
Maximizing $\mathcal{F}$ selects the VD assignment whose tightest resource has the most headroom.

When resources are asymmetrically loaded, e.g., a heavily used HA alongside a lightly loaded CPU, this objective can shrink the VDs of segments on the underloaded resource and expand those on the bottleneck, redistributing each task's end-to-end deadline budget where it is most needed.

Using the continuous demand bounds and fixed overhead values above, we implement this objective by introducing a scalar variable $\gamma$ and replacing the schedulability row (the last row) of Eq.~\eqref{eq:lp-feas} with
\begin{equation*}
\small
\begin{aligned}
    &\sum_{\substack{(i,k):\\\rho_{i,k}=R}}u_{i,k,t_0,t}+\Omega_R(t_0,t,\mathcal{V})+B_R + \blue   {\gamma t}
      \le  t,
    &\forall R, \forall(t_0,t)\in\mathcal{T},
\end{aligned}
\end{equation*}
so that the LP objective becomes $\max\;\gamma$.
The remaining constraints in Eq.~\eqref{eq:lp-feas} are unchanged.
We note, however, that maximizing $\gamma$ does not by itself guarantee convergence of the LP refinement.
The slack-balancing objective guides the search toward assignments with more slack on the bottleneck resource, but acceptance still requires Eq.~\eqref{eq:exact_dbf}.
Its practical effectiveness is evaluated in \S\ref{subsec:lp_eval}.
The constraints and slack-balancing objective above are used together in the following four steps:
\begin{enumerate}[label=\textbullet~\textbf{Step \arabic*:}, leftmargin=*]
    \item Evaluate $v^{\text{prop}}$ and then $v^{\text{eq}}$ from Eq.~\eqref{eq:vddl_floor} against the \emph{exact} test of Eq.~\eqref{eq:exact_dbf}; if either passes, declare schedulable. Otherwise, use $v^{\text{prop}}$ as the initial assignment.
    \item Solve the LP with objective $\max\;\gamma$, using the current checkpoints and overhead values, to obtain a candidate assignment $\mathcal{V}^*$.
    \item Test $\mathcal{V}^*$ using Eq.~\eqref{eq:exact_dbf}. If it passes, declare schedulable. Otherwise, update the assignment-dependent LP constraints using $\mathcal{V}^*$ and return to Step~2 to solve the updated LP for a new candidate.
    \item If the LP cannot return a candidate or the iteration limit is reached without a passing assignment (evaluated in \S\ref{subsec:lp_eval}), report that no schedulable assignment was found.
\end{enumerate}

Fig.~\ref{fig:lp-step1} and Fig.~\ref{fig:lp-step2} illustrate the iterative LP refinement.
If the initial assignment $\mathcal{V}^0$ passes the test, the LP is bypassed.
Otherwise, the LP produces a new candidate $\mathcal{V}^1$, which is checked using Eq.~\eqref{eq:exact_dbf}.

Each LP solve fixes the selected checkpoints $(t_0,t)$ and $\Omega_R(t_0,t)$ at the current assignment.
Since the continuous demand bound may exclude assignments satisfying Eq.~\eqref{eq:exact_dbf}, and overhead may change with the assignment, each candidate is checked using Eq.~\eqref{eq:exact_dbf}, with recomputed checkpoints and overhead.

\begin{table}[h]
\small
\caption{Taskset used in example.~\ref{example:stealing}}\label{tab:example2}
\begin{tabular}{llll}
\hline
Task              & Segments                                    & D=T & $\Phi_i$ \\ \hline
$\tau_1$ (orange) & $C_{1,1}=1$, $C_{1,2}=6$ (HA), $C_{1,3}=1$ & 20  & 0      \\
$\tau_2$ (blue)   & $C_{2,1}=2$, $C_{2,2}=6$ (HA), $C_{2,3}=1$ & 18  & 0      \\
$\tau_3$ (pink)   & $C_{3,1}=2$, $C_{3,2}=6$ (HA), $C_{3,3}=1$ & 18  & 0      \\ \hline
\end{tabular}
\end{table}
\begin{example}[Balancing deadlines]
\label{example:stealing}
Let's consider a platform with 2 CPUs and 1 HA. We have three multi-segment tasks listed in Table~\ref{tab:example2}. In this system, the CPUs are underutilized, but the shared HA is a massive bottleneck. $\tau_1$ and $\tau_2$ are assigned to CPU 0 and $\tau_3$ is assigned to CPU 1.

Under naive global EDF (Fig.~\ref{fig:example2_naive}), CPU 0 prioritizes $\tau_2$ due to its tighter absolute deadline. Consequently, $\tau_1$ is blocked on the CPU, delaying the release of its heavy HA workload. This forced serialization at the CPU level propagates to the shared HA, causing $\tau_1$ to finish its final CPU segment at $t=21$, missing its deadline. If we attempt to apply proportional VDs (Fig.~\ref{fig:example2_prop}), the model assigns large virtual execution windows to the CPU segments (e.g., $v_{2,1}=4$). These act as strict release guards, forcing the bottlenecked HA to sit artificially idle for the first 2.5 time units, resulting in cascading deadline misses.

The proposed LP resolves this by searching over the entire VD polytope rather than committing to the closed-form proportional split. Because the CPU schedulability constraints have ample slack while the HA constraints are binding, the LP shrinks the initial CPU VDs (e.g.\ $v_{1,1}=1, v_{2,1}=3, v_{3,1}=2$) to an asymmetric assignment that proportional cannot reach. The tighter CPU windows pull each task's second segments' release offset forward (e.g.\ $\tau_1$'s HA segment release moves from $t=2.5$ to $t=1$), eliminating the HA idle time that proportional VDs introduce. The resulting $\mathcal{V}^*$ exact-verifies under Eq.~\eqref{eq:exact_dbf}, so all three tasks meet their deadlines.

\begin{figure}
    \centering
    \begin{subfigure}[b]{\linewidth}
    \centering
    \vspace{-1\baselineskip}
        \includegraphics[width=0.9\linewidth]{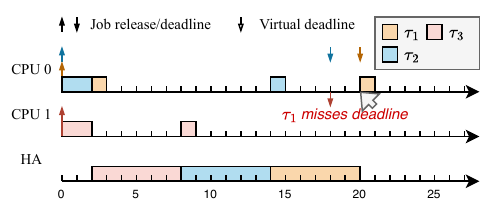}
        \vspace{-1\baselineskip}\caption{Naive global EDF}
        \label{fig:example2_naive}
    \end{subfigure}
    \begin{subfigure}[b]{\linewidth}
    \centering
        \includegraphics[width=0.9\linewidth]{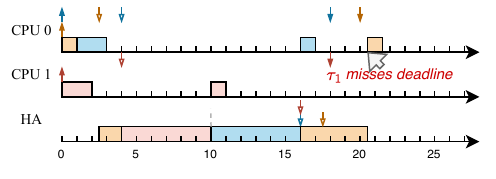}
        \vspace{-1\baselineskip}\caption{Proportional virtual deadline (PD) EDF}
        \label{fig:example2_prop}
    \end{subfigure}
    \begin{subfigure}[b]{\linewidth}
    \centering
        \includegraphics[width=0.9\linewidth]{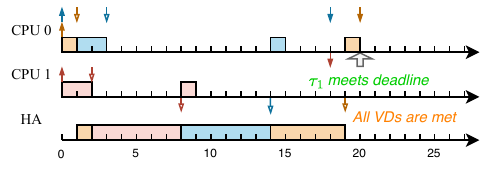}
        \vspace{-1\baselineskip}\caption{Our LP-based virtual deadline EDF}
        \label{fig:example2_lp}
    \end{subfigure}
\caption{Schedule of example~\ref{example:stealing}, assuming partitioned scheduling with no preemption cost and no $C^m_{i,k}$.}
\label{fig:example2}
\end{figure}

\end{example}

\subsection{Absence of Self-Suspension Time Anomaly}\label{subsec:no-anomaly}
A well-known issue in scheduling with self-suspension is the \emph{time anomaly}, which occurs when a shorter execution
or suspension lets a segment resume earlier and increase the response time of another task~\cite{lin2023scheduling,chen2019many}. Lin et al.~\cite{lin2023scheduling} eliminate it on a uniprocessor by enforcing per-job release times from an offline nominal schedule. Our fixed offsets play a similar role. We show that the anomaly cannot cause a deadline miss in our model, even with multiple preemptive resources and preemption overhead.


\begin{theorem}[No Timing Anomaly]\label{thm:no-anomaly}
Let $\mathcal{V}$ satisfy C1 and Eq.~\eqref{eq:exact_dbf}. Then every job meets its end-to-end deadline even if segments execute for less than their WCETs at runtime. 
Moreover, for the same $\mathcal{V}$, Eq.~\eqref{eq:exact_dbf} still holds if any $C_{i,k}$ is reduced.
\end{theorem}

\begin{proof}
The proof of Theorem~\ref{thm:sound} uses only bounds that do not depend on actual execution times. Each segment is released at its fixed offset $\Phi_{i,k}$ once its predecessor meets its virtual deadline, so an early completion does not move any release. 
The DBF uses $C_{i,k}$ as an upper bound on execution. $\Omega_{HA}$ counts preemptive arrivals from the windows of $\mathcal{V}$ only (Def.~\ref{def:preemptive-arrival}), and its exclusion test $Q_j\le 0$ uses the auxiliary costs $E_i$. $B_R$ is a constant. 
Hence, the argument of Theorem~\ref{thm:sound} holds for any execution that does not exceed the WCETs. 
For the second part, reducing $C_{i,k}$ decreases the DBF and the auxiliary costs $E_i$. Smaller costs can only lower $Q_j$ and thus exclude more arrivals from $\Omega_{HA}$. Hence, no term of Eq.~\eqref{eq:exact_dbf} increases.
\end{proof}

\section{Evaluation}\label{sec:evaluation}

\subsection{Schedulability Experiments}

\begin{figure}[t]
\centering
\begin{subfigure}[t]{0.8\linewidth}
\includegraphics[width=\linewidth]{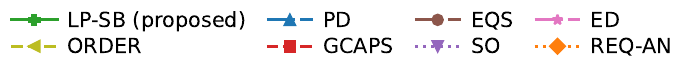}
\end{subfigure}

\begin{subfigure}[t]{0.49\linewidth}
    \vspace{-1.5\baselineskip}
    \captionsetup{justification=centering}
    \caption{Default parameters}\vspace{-1pt}
    \includegraphics[width=\linewidth]{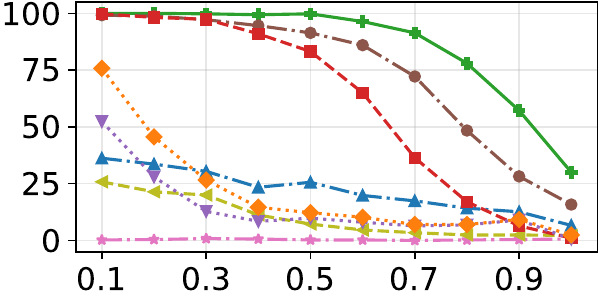}
    \label{fig:m1-baseline}
\end{subfigure}
\begin{subfigure}[t]{0.49\linewidth}
    \vspace{-1.5\baselineskip}
    \captionsetup{justification=centering}
    \caption{$n/M \in [4, 6]$}\vspace{-1pt}
    \includegraphics[width=\linewidth]{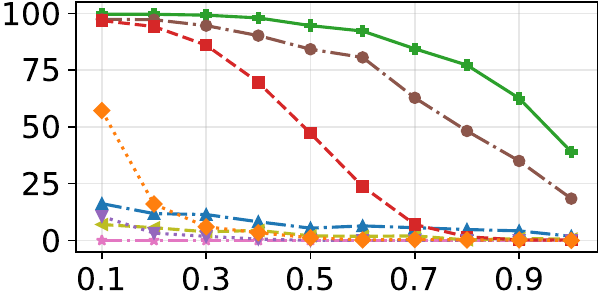}
    \label{fig:m1-manytasks}
\end{subfigure}

\begin{subfigure}[t]{0.49\linewidth}
\vspace{-1.2\baselineskip}
    \captionsetup{justification=centering}
    \caption{$A/C \in [0.1, 0.5]$}\vspace{-1pt}
    \includegraphics[width=\linewidth]{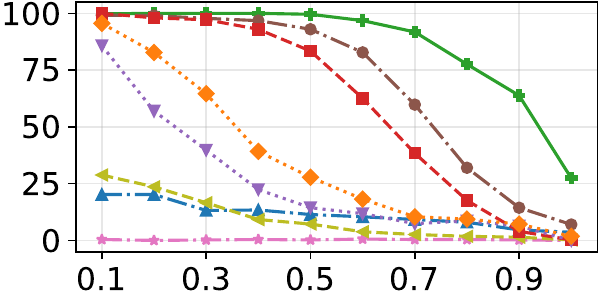}
    \label{fig:m1-cpudom}
\end{subfigure}
\begin{subfigure}[t]{0.49\linewidth}
\vspace{-1.2\baselineskip}
    \captionsetup{justification=centering}
    \caption{$A/C \in [2, 5]$}\vspace{-1pt}
    \includegraphics[width=\linewidth]{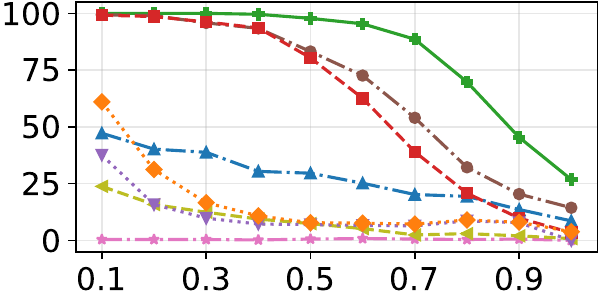}
    \label{fig:m1-gpudom}
\end{subfigure}

\begin{subfigure}[t]{0.49\linewidth}
\vspace{-1.2\baselineskip}
    \captionsetup{justification=centering}
    \caption{$\eta_g \in [1, 2]$}\vspace{-1pt}
    \includegraphics[width=\linewidth]{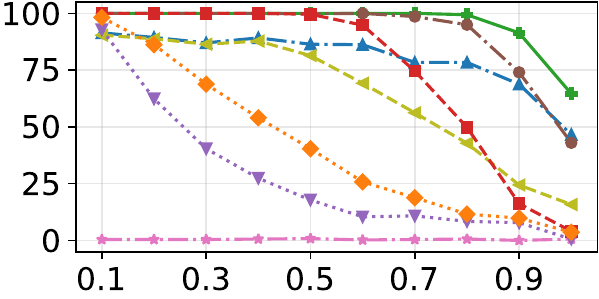}
    \label{fig:m1-fewseg}
\end{subfigure}
\begin{subfigure}[t]{0.49\linewidth}
\vspace{-1.2\baselineskip}
    \captionsetup{justification=centering}
    \caption{$\eta_g \in [4, 7]$}\vspace{-1pt}
    \includegraphics[width=\linewidth]{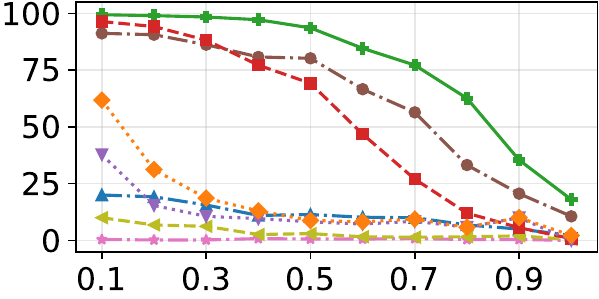}
    \label{fig:m1-manyseg}
\end{subfigure}

\begin{subfigure}[t]{0.49\linewidth}
    \vspace{-1.2\baselineskip}
    \captionsetup{justification=centering}
    \caption{$C^m/A \in [0.3, 0.5]$}\vspace{-1pt}
    \includegraphics[width=\linewidth]{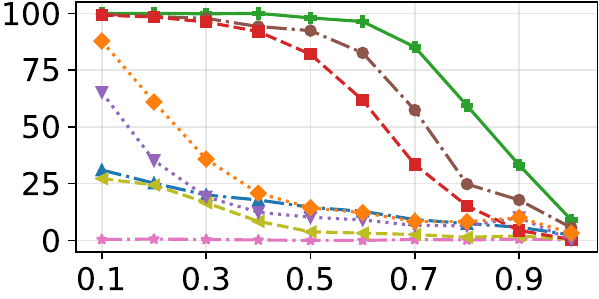}

    \label{fig:m1-highdisp}
\end{subfigure}
\begin{subfigure}[t]{0.49\linewidth}
    \vspace{-1.2\baselineskip}
    \captionsetup{justification=centering}
    \caption{$C^m/A \in [0.01, 0.05]$}\vspace{-1pt}
    \includegraphics[width=\linewidth]{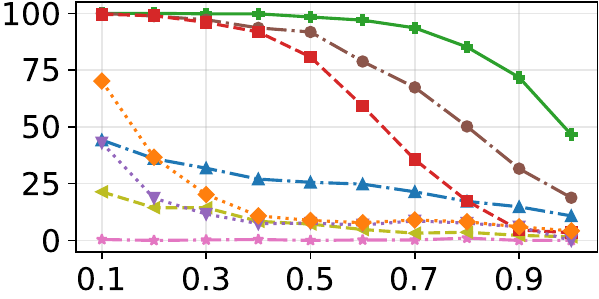}
    \label{fig:m1-lowdisp}
\end{subfigure}
    \vspace{-1.2\baselineskip}
\caption{Schedulability ($M$ = 1; x-axis: util.; y-axis: sched.\%)}\label{fig:m1-eval}
\end{figure}

\begin{figure}[t]
\centering
\begin{subfigure}[t]{\linewidth}
\centering
\includegraphics[width=0.75\linewidth]{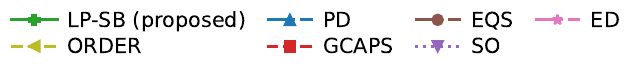}
\end{subfigure}
\begin{subfigure}[t]{0.49\linewidth}
    \vspace{-1.5\baselineskip}
    \captionsetup{justification=centering}
    \caption{Default parameters}\vspace{-1pt}
    \includegraphics[width=\linewidth]{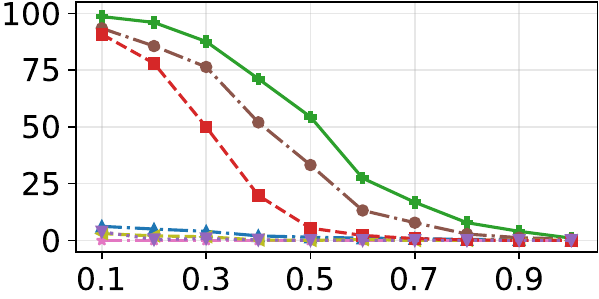}
    \label{fig:m2-baseline}
\end{subfigure}
\begin{subfigure}[t]{0.49\linewidth}
    \vspace{-1.5\baselineskip}
    \captionsetup{justification=centering}
    \caption{$n/M \in [4, 6]$}\vspace{-1pt}
    \includegraphics[width=\linewidth]{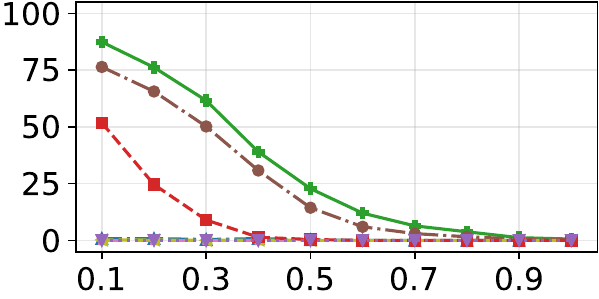}
    \label{fig:m2-manytasks}
\end{subfigure}

\begin{subfigure}[t]{0.49\linewidth}
    \vspace{-1.2\baselineskip}
    \captionsetup{justification=centering}
    \caption{$A/C \in [0.1, 0.5]$}\vspace{-1pt}
    \includegraphics[width=\linewidth]{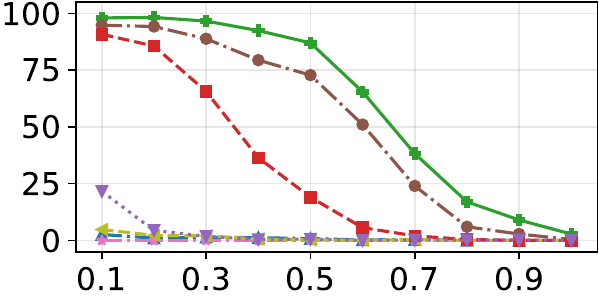}
    \label{fig:m2-cpudom}
\end{subfigure}
\begin{subfigure}[t]{0.49\linewidth}
    \vspace{-1.2\baselineskip}
    \captionsetup{justification=centering}
    \caption{$A/C \in [2, 5]$}\vspace{-1pt}
    \includegraphics[width=\linewidth]{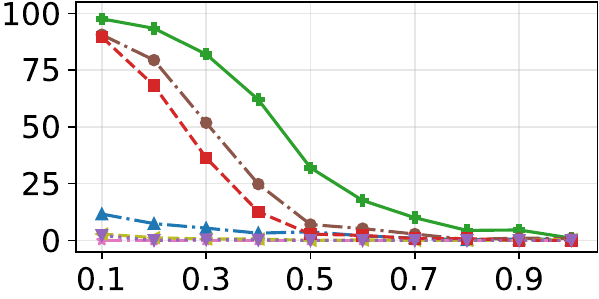}
    \label{fig:m2-gpudom}
\end{subfigure}

\begin{subfigure}[t]{0.49\linewidth}
    \vspace{-1.2\baselineskip}
    \captionsetup{justification=centering}
    \caption{$\eta_g \in [1, 2]$}\vspace{-1pt}
    \includegraphics[width=\linewidth]{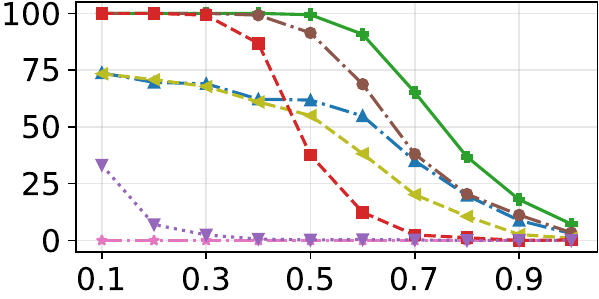}
    \label{fig:m2-fewseg}
\end{subfigure}
\begin{subfigure}[t]{0.49\linewidth}
    \vspace{-1.2\baselineskip}
    \captionsetup{justification=centering}
    \caption{$\eta_g \in [4, 7]$}\vspace{-1pt}
    \includegraphics[width=\linewidth]{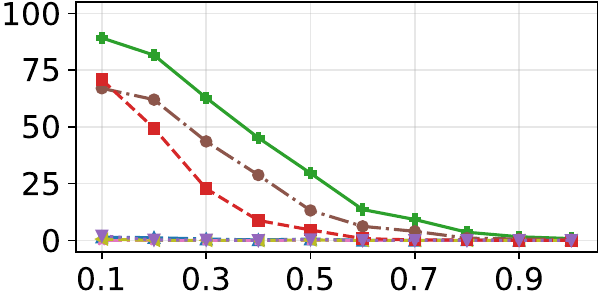}
    \label{fig:m2-manyseg}
\end{subfigure}

\begin{subfigure}[t]{0.49\linewidth}
    \vspace{-1.2\baselineskip}
    \captionsetup{justification=centering}
    \caption{$C^m/A \in [0.3, 0.5]$}\vspace{-1pt}
    \includegraphics[width=\linewidth]{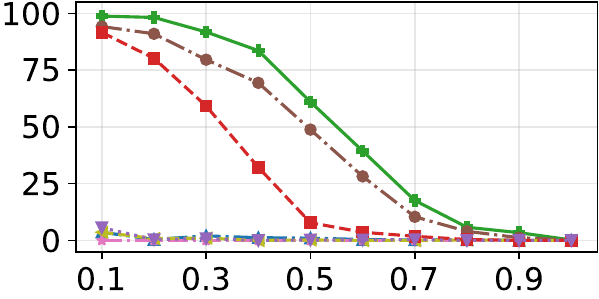}
    \label{fig:m2-highdisp}
\end{subfigure}
\begin{subfigure}[t]{0.49\linewidth}
    \vspace{-1.2\baselineskip}
    \captionsetup{justification=centering}
    \caption{$C^m/A \in [0.01, 0.05]$}\vspace{-1pt}
    \includegraphics[width=\linewidth]{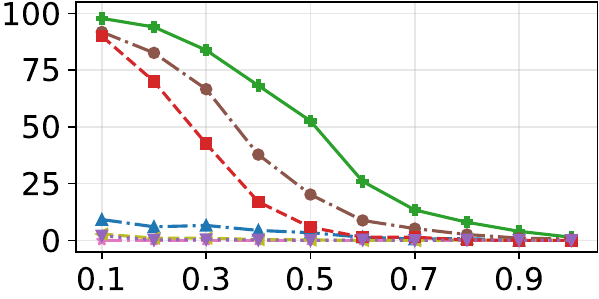}
    \label{fig:m2-lowdisp}
\end{subfigure}
\vspace{-1.2\baselineskip}
\caption{Schedulability ($M$ = 2; x-axis: util.; y-axis: sched.\%)}\label{fig:m2-eval}
\end{figure}

\begin{figure}[t]
\centering
\begin{subfigure}[t]{\linewidth}
\centering
\includegraphics[width=0.75\linewidth]{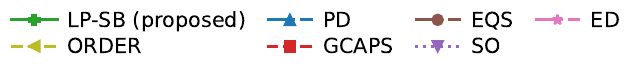}
\end{subfigure}
\begin{subfigure}[t]{0.49\linewidth}
    \vspace{-1.5\baselineskip}
    \captionsetup{justification=centering}
    \caption{Default parameters}\vspace{-1pt}
    \includegraphics[width=\linewidth]{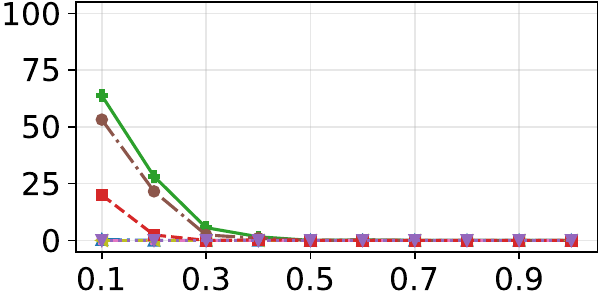}
    \label{fig:m4-baseline}
\end{subfigure}
\begin{subfigure}[t]{0.49\linewidth}
    \vspace{-1.5\baselineskip}
    \captionsetup{justification=centering}
    \caption{$n/M \in [4, 6]$}\vspace{-1pt}
    \includegraphics[width=\linewidth]{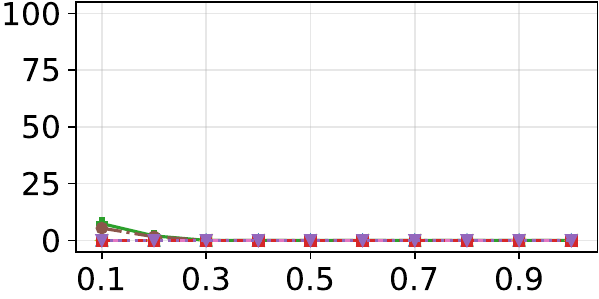}
    \label{fig:m4-manytasks}
\end{subfigure}

\begin{subfigure}[t]{0.49\linewidth}
    \vspace{-1.2\baselineskip}
    \captionsetup{justification=centering}
    \caption{$A/C \in [0.1, 0.5]$}\vspace{-1pt}
    \includegraphics[width=\linewidth]{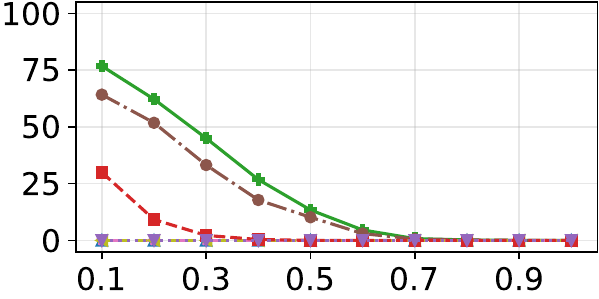}
    \label{fig:m4-cpudom}
\end{subfigure}
\begin{subfigure}[t]{0.49\linewidth}
    \vspace{-1.2\baselineskip}
    \captionsetup{justification=centering}
    \caption{$A/C \in [2, 5]$}\vspace{-1pt}
    \includegraphics[width=\linewidth]{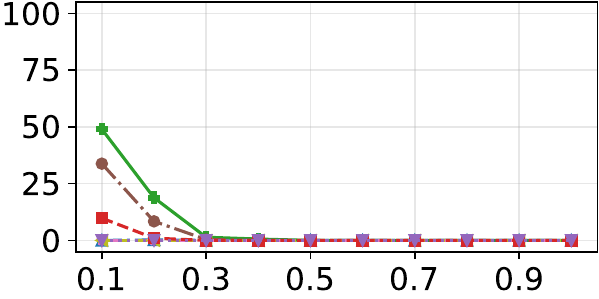}
    \label{fig:m4-gpudom}
\end{subfigure}

\begin{subfigure}[t]{0.49\linewidth}
    \vspace{-1.2\baselineskip}
    \captionsetup{justification=centering}
    \caption{$\eta_g \in [1, 2]$}\vspace{-1pt}
    \includegraphics[width=\linewidth]{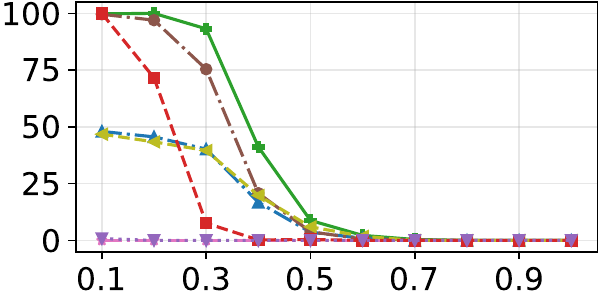}
    \label{fig:m4-fewseg}
\end{subfigure}
\begin{subfigure}[t]{0.49\linewidth}
    \vspace{-1.2\baselineskip}
    \captionsetup{justification=centering}
    \caption{$\eta_g \in [4, 7]$}\vspace{-1pt}
    \includegraphics[width=\linewidth]{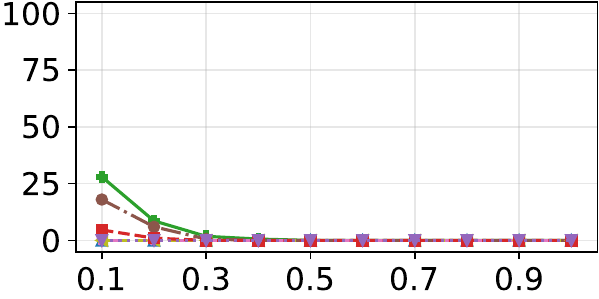}
    \label{fig:m4-manyseg}
\end{subfigure}

\begin{subfigure}[t]{0.49\linewidth}
    \vspace{-1.2\baselineskip}
    \captionsetup{justification=centering}
    \caption{$C^m/A \in [0.3, 0.5]$}\vspace{-1pt}
    \includegraphics[width=\linewidth]{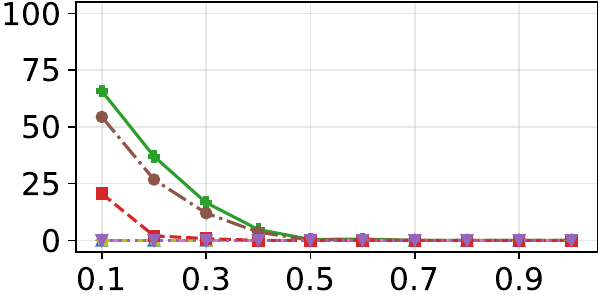}
    \label{fig:m4-highdisp}
\end{subfigure}
\begin{subfigure}[t]{0.49\linewidth}
    \vspace{-1.2\baselineskip}
    \captionsetup{justification=centering}
    \caption{$C^m/A \in [0.01, 0.05]$}\vspace{-1pt}
    \includegraphics[width=\linewidth]{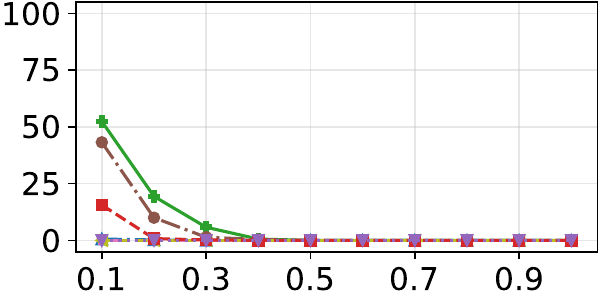}
    \label{fig:m4-lowdisp}
\end{subfigure}
\vspace{-1.2\baselineskip}
\caption{Schedulability ($M$ = 4; x-axis: util.; y-axis: sched.\%)}\label{fig:m4-eval}
\end{figure}

\subsubsection{Taskset Generation}

Table~\ref{tab:params_for_taskset_generation} lists the default parameters for taskset generation.
For each CPU core, the number of tasks is drawn uniformly from the configured range, and the per-task utilization is distributed using the UUniFast algorithm~\cite{bini2005measuring}.
We generate semi-harmonic tasksets by uniformly sampling task periods from $\{40,60,80,...,400,480\}$\,ms.
Each task's total execution requirements ($U_i \cdot T_i$) is split into CPU and HA portions according to the $A_i/C_i$ ratio, then further divided among $\eta^c_i$ CPU segments and $\eta^a_i$ HA segments via UUniFast.
Within each GPU segment, the execution is decomposed into miscellaneous CPU-side overhead $C^m_{i,k}$ and pure device-side GPU execution $C^e_{i,k}$, controlled by the $C^m/A$ ratio.

\begin{table}[h]
\small
\caption{Default parameters for taskset generation}
\centering
\begin{tabular}{l|l}
\hline
\textbf{Parameters}                                & \textbf{Default Value}       \\ \hline
Number of tasks per CPU ($n/M$)                    & [2, 4]      \\
Ratio of HA-using tasks                           & [80, 100] \%   \\
Task Period ($T_i$)                                & [40, 60,...,480] ms \\
Number of HA segments per task ($\eta^a_i$)       & [3, 5]      \\
Ratio of HA exec. to CPU exec. ($A_i/C_i$)       & [0.5, 2]    \\
Ratio of HA misc. in HA exec. ($C^m_i/A_i$)     & [0.1, 0.3]  \\
Per-dispatch cost ($\Delta_{cost}\!=\!\alpha\!+\!\theta$\footnote{We use GPU as the example HA with a very conservative value for the preemption cost as reported in~\cite{wang2024gcaps}, but our implementation and measurements in~\S\ref{subsec:case_study} shows significantly smaller values.}) & 1 ms     \\
CPU software-path component ($\alpha$)           & 0.25 ms  \\ \hline
\end{tabular}
\label{tab:params_for_taskset_generation}
\end{table}
We evaluate three platform configurations with $M \in \{1, 2, 4\}$ CPU cores, all sharing a single HA.
For each configuration, we run eight experiments each with 500 tasksets. 
The first experiment uses the default values of all parameters.
Then we vary each default parameter at a time to stress a specific aspect and the value is randomly generated based on the range. The varied parameters are listed below, with each corresponding to one setting in Fig.~\ref{fig:m1-eval},~\ref{fig:m2-eval} and~\ref{fig:m4-eval}:
\begin{itemize}[leftmargin=*]
    \item (b) many tasks per core ($n/M \in [4, 6]$)
    \item (c) CPU-dominated workloads ($A/C \in [0.1, 0.5]$)
    \item (d) HA-dominated workloads ($A/C \in [2, 5]$)
    \item (e) few HA segments ($\eta^A \in [1, 2]$)
    \item (f) many HA segments ($\eta^A \in [4, 7]$)
    \item (g) low HA misc. ($C^m/A \in [0.01, 0.05]$)
    \item (h) high HA misc. ($C^m/A \in [0.3, 0.5]$)
\end{itemize}


\subsubsection{Baselines and Adaptations}
We compare the following eight approaches, all adapted to our system model of $M$ partitioned CPU cores sharing one preemptive HA.



\noindent\textbf{LP-SB (EDF; proposed)}: our LP-based virtual-deadline search (Eqs.~\eqref{eq:lp-feas} and~\eqref{eq:lp-obj}). Every accepted assignment passes Eq.~\eqref{eq:exact_dbf}. We use HiGHS~\cite{HiGHs} as the LP solver.

\noindent\textbf{PD (EDF)}~\cite{kao1997deadline,dinatale1994dynamic}: proportional deadline, the classical rule that divides $D_i$ among the segments in proportion to their execution requirements (Eq.~\eqref{eq:vddl_init}).

\noindent\textbf{EQS (EDF)}~\cite{kao1997deadline}: equal slack. Each segment receives its execution requirement plus an equal share of the task's remaining slack, $v_{i,k}=C_{i,k}+(D_i-\sum_j C_{i,j})/\eta_i$.

\noindent\textbf{ED (EDF)}~\cite{kao1997deadline}: effective deadline. Local deadlines are set as late as the remaining execution permits: the first segment receives all available slack, while each later segment receives exactly its execution requirement.

\noindent\textbf{ORDER (EDF)}~\cite{serreli2009deadline}: analytic deadline assignment for distributed multi-segment tasks. Each task's segments on each resource are ranked by execution cost, and their windows are assigned using cumulative costs and optimized resource demand slopes, subject to the end-to-end deadline. 

\noindent\textbf{GCAPS (FP)}~\cite{wang2024gcaps}: the self-suspending response-time analysis under partitioned fixed-priority CPU scheduling and preemptive HA scheduling. We use the basic rate-monotonic variant.

\noindent\textbf{SO (EDF)}~\cite{chen2019many}: suspension-oblivious analysis. For a non-preemptive EDF HA, our adaptation bounds suspension using device execution, a conservative busy-window bound covering competing carry-in and newly arriving work, and local dispatch blocking. The waiting bound ignores HA priority order. Host and dispatch execution are charged to CPU WCET, which is then inflated by the suspension bound before applying the per-core EDF utilization test.

\noindent\textbf{REQ-AN (EDF, $M{=}1$ only)}~\cite{gunzel2025requirement}: requirement-based analysis for dynamic self-suspending tasks under uniprocessor EDF. We use SO's host-cost accounting and conservative HA suspension bounds, retaining CPU execution and suspension as separate inputs. 




\subsubsection{Sensitivity Tests}

\noindent\textbf{Uniprocessor} ($M{=}1$, Fig.~\ref{fig:m1-eval}).
In the uniprocessor setting, LP-SB consistently achieves the highest schedulability across all eight parameter presets.
EQS generally achieves the second-highest schedulability after LP-SB. Its equal slack allocation gives short segments more room to absorb blocking and preemption overhead than proportional allocation.


\noindent\textbf{Two cores} ($M{=}2$, Fig.~\ref{fig:m2-eval}).
The two-core results generally follow the policy ranking observed for $M=1$, but schedulability declines at lower utilizations, particularly in Fig.~\ref{fig:m2-manytasks},~\ref{fig:m2-gpudom} and~\ref{fig:m2-manyseg}. With two CPUs sharing one HA, the higher HA execution demand in Fig.~\ref{fig:m2-gpudom} and more frequent HA requests in Fig.~\ref{fig:m2-manytasks} and~\ref{fig:m2-manyseg} increase contention and associated dispatch and preemption overhead.


\noindent\textbf{Four cores} ($M{=}4$, Fig.~\ref{fig:m4-eval}).
With four cores sharing one HA, the system is heavily HA-constrained. LP-SB outperforms all the other approaches constantly.

From Fig.~\ref{fig:m1-eval},~\ref{fig:m2-eval} and~\ref{fig:m4-eval}, we observe that the schedulability starts to drop early as $M$ grows. This is because total demand on the shared HA scales with $M$ (more CPU cores $\rightarrow$ more concurrent HA-using tasks competing for the same accelerator), so the HA bottleneck binds at lower per-CPU utilization.

\subsection{LP Performance}\label{subsec:lp_eval}
\begin{figure}[t]
\centering
\includegraphics[width=\columnwidth]{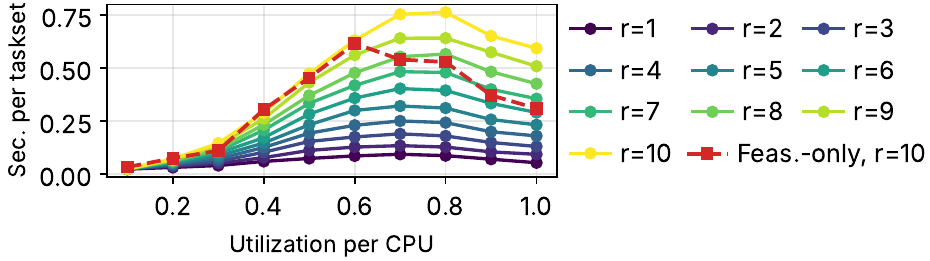}
\caption{Mean analysis time per taskset of LP-SB ($M{=}2$).}\label{fig:lp_perf_time}
\end{figure}

To evaluate the impact of the iterative LP refinement and examine its convergence, we fix the experiment to a single setting ($M=2$, default
parameters in Table~\ref{tab:params_for_taskset_generation}).  We vary the maximum refinement rounds from $r=1$ to $r=10$ and include a feasibility-only LP with $obj=0$ and $\gamma=0$ using the same iterative procedure, including the seeds, search steps, and exact verification. 
Table~\ref{tab:lp_perf} reports schedulability, with Seeds-only ($v^{prop}$ and $v^{eq}$) alone
(i.e., without the LP search) as a reference.
Fig.~\ref{fig:lp_perf_time} reports the mean analysis time per taskset.

The gain of LP-SB over Seeds-only comes from the iterative refinement. With $r=1$, LP-SB improves on Seeds-only by at most $2.5$ points (in green), whereas with $r=10$ it improves by $12.5$ to $19$ points for $0.4\le U/M\le0.6$ (e.g., from $49\%$ to $68\%$ at $U/M=0.5$; in blue). Increasing $r$ from $3$ to $10$ still adds up to $10.5\%$ difference (in red), but more than triples the analysis time. 
Hence, $r$ trades analysis time for schedulability. 

In Fig.~\ref{fig:lp_perf_time}, the analysis time of all the settings first rises with utilization, since more tasksets fail at Seeds-only and enter the LP search. 
Beyond $U/M=0.8$, the curves fall, since candidates fail the exact test earlier. 
Due to the effect illustrated in Fig.~\ref{fig:lp-obj0}, the candidates of the feasibility-only variant often fail the exact test, so its schedulability stays close to that of Seeds-only, as shown in Table~\ref{tab:lp_perf}. The same effect often makes its LP infeasible after a few rounds, which ends the search early and explains its earlier drop in the red curve.

\begin{table}[t]
\centering
\caption{Schedulability (\%) of LP-SB with variants.}
\label{tab:lp_perf}
\footnotesize
\setlength{\tabcolsep}{2pt}
\begin{tabular}{l*{10}{r}}
\hline
$U/M$ & 0.1 & 0.2 & 0.3 & 0.4 & 0.5 & 0.6 & 0.7 & 0.8 & 0.9 & 1.0 \\
\hline
Seeds-only & 99.0 & 96.0 & 89.0 & 70.5 & \blue{49.0} & \teal{28.0} & 18.5 & 6.5 & 4.0 & 1.0 \\
LP-SB, $r{=}1$ & 99.0 & 96.5 & 91.5 & 72.5 & 50.5 & \teal{30.5} & 19.0 & 7.0 & 4.0 & 1.0 \\
LP-SB, $r{=}3$ & 100.0 & 96.5 & 92.0 & 80.5 & 59.5 & \purple{34.5} & 23.5 & 9.5 & 4.0 & 1.5 \\
LP-SB, $r{=}10$ & 100.0 & 97.5 & 93.0 & 83.0 & \blue{68.0} & \purple{45.0} & 28.0 & 10.5 & 4.5 & 2.0 \\
Feas.-only, $r{=}10$ & 99.0 & 96.0 & 90.5 & 74.0 & 50.5 & 28.0 & 19.5 & 7.0 & 4.0 & 1.0 \\
\hline
\end{tabular}
\end{table}

\subsection{System Evaluation}\label{subsec:sys_eval}

\subsubsection{Implementation}
We use a CPU-GPU heterogeneous system as the example platform to implement the proposed EDF scheduling framework. We use an NVIDIA Jetson Xavier NX as the platform, featuring a 6-core ARM Carmel CPU and an NVIDIA Volta GPU with 384 CUDA cores, sharing a unified memory subsystem. Our accelerator-side preemption mechanism builds on the GCAPS framework~\cite{wang2024gcaps}, which modifies the NVIDIA kernel driver to manage the GPU runlist. In particular, only the Time-Sliced Groups (TSGs) of the highest-priority task are placed on the hardware runlist, while all other tasks' TSGs are held in a pending set. When a higher-priority task arrives, the driver moves the currently running TSGs to pending, inserts the new task's TSGs into the runlist, and triggers a hardware context switch.

We extend GCAPS with a new IOCTL entry for EDF scheduling. Unlike the original fixed-priority path, which reads priority from the Linux \texttt{task\_struct}, the EDF IOCTL receives the absolute deadline directly as an argument. This decouples GPU scheduling from the CPU scheduling class and allows per-segment deadline assignment (\S\ref{sec:approach}).\footnote{We also shorten the scheduling path of the GCAPS driver by removing redundant channel scans and runlist-update checks. As reported in~\cite{wang2024gcaps}, the observed worst-case round trip reached 1000\,$\mu$s. \S\ref{subsec:case_study} reports the new costs.}.

In userspace, CPU~0 hosts the control threads under \texttt{SCHED\_FIFO}. Each CPU segment runs in its own thread, whose \texttt{SCHED\_DEADLINE} parameters are set at the start of each window as $C^*_{i,k}$, deadline at the window end, and period equal to the relative deadline.
For a GPU segment, the preceding CPU segment launches the kernels on a \texttt{cudaStreamNonBlocking} stream and sends a request to the dispatcher on CPU~0. When the GPU window starts, the dispatcher issues the admission IOCTL on behalf of the task, with the window end as the deadline. A completion thread on CPU~0 waits for the kernels on a \texttt{cudaEventBlockingSync} event, so it blocks instead of spinning. The controller then issues the removal IOCTL. 
The driver selects the running GPU segment by EDF. All compared policies share this runtime.


\subsubsection{Case Study}\label{subsec:case_study}

\begin{table}[t]
\centering
\caption{Taskset used in the case study.}
\label{tab:taskset}
\small
\setlength{\tabcolsep}{4pt}
\begin{tabular}{lrrrrr}
\hline
Task & CPU & $C_{i,1}$ (ms) & $C^e_{i,2}$ (ms) & $C_{i,3}$ (ms) & $C^m_{i,2}$ (ms) \\
\hline
$\tau_1$ & 1 & 0.8 & 2.2 & 0.8 & 1.0 \\
$\tau_2$ & 2 & 0.7 & 2.7 & 1.4 & 2.4 \\
$\tau_3$ & 1 & 0.8 & 2.2 & 0.8 & 1.0 \\
$\tau_4$ & 2 & 0.7 & 2.1 & 1.4 & 0.9 \\
\hline
\end{tabular}
\end{table}

\begin{table}[t]
\centering
\caption{Analysis and observed behavior for the taskset.}
\label{tab:balanced-lp-results}
\small
\setlength{\tabcolsep}{4pt}
\begin{tabular}{lcrr}
\hline
Policy & Analysis & Observed preemptions & E2E misses \\
\hline
LP-SB     & Accept &     0 & 0 \\
PD        & Reject & 1,000 & 0 \\
EQS       & Reject & 1,000 & 0 \\
Naive EDF & Not applicable     &     0 & 0 \\
\hline
\end{tabular}
\end{table}

\begin{figure}
    \centering
    \begin{subfigure}{\linewidth}
    \centering
        \includegraphics[width=0.95\linewidth]{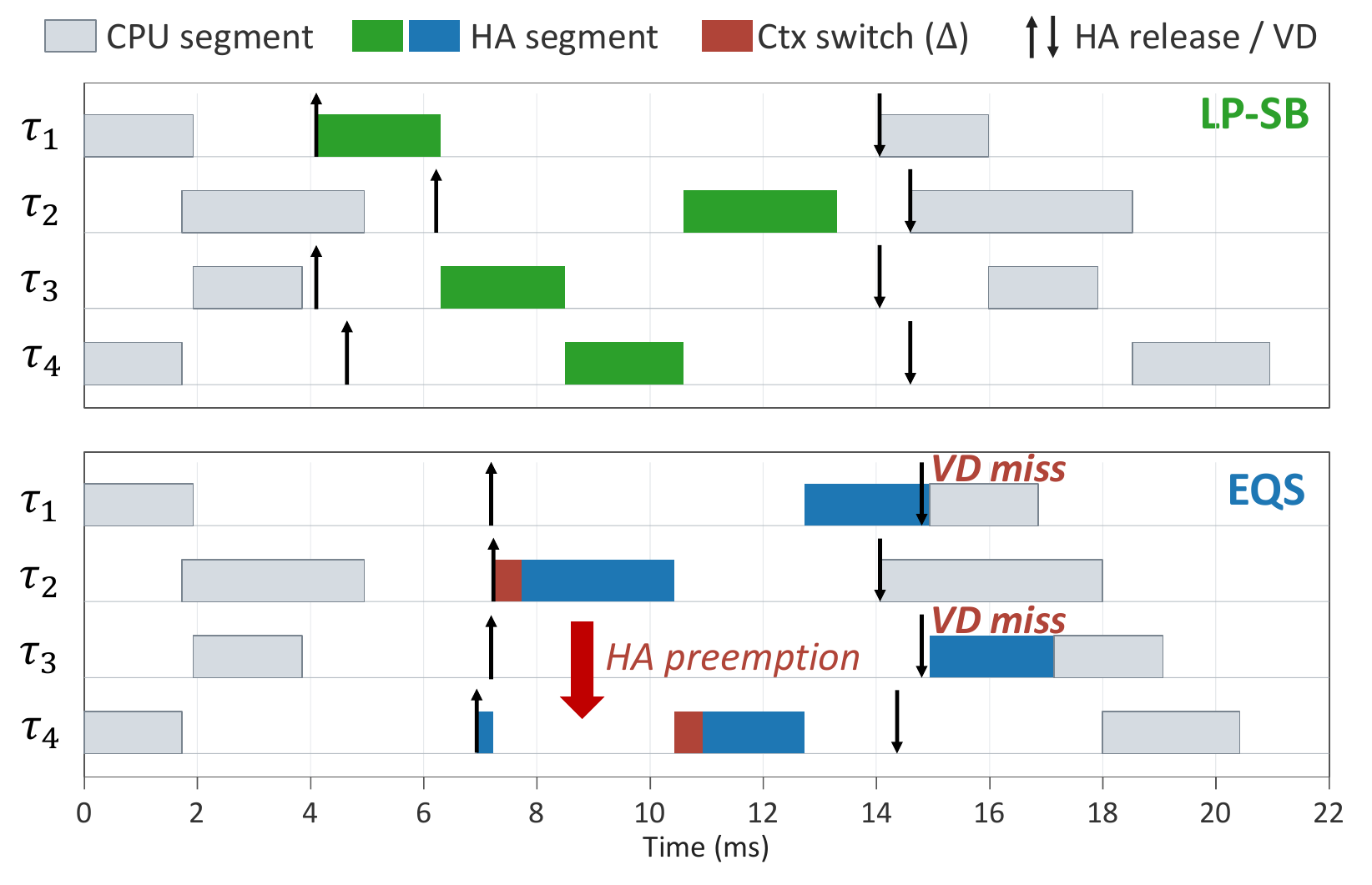}
    \vspace{-0.5\baselineskip}
    \caption{Assigned HA releases and deadlines, in milliseconds}
    \label{fig:lp-traffic-sketch}
    \end{subfigure}
    
    \begin{subfigure}{\linewidth}
    \centering
        \includegraphics[width=.8\linewidth]{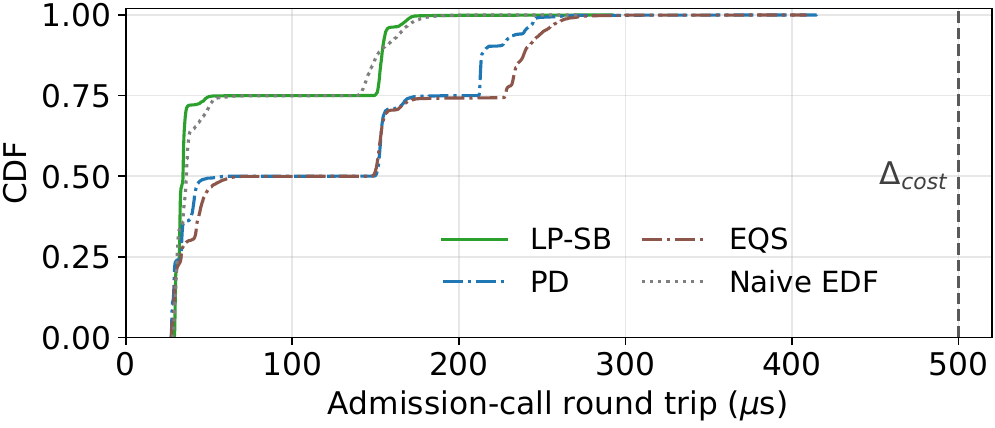}
        \vspace{-5pt}
        \caption{User- and kernel-space round trip of admission calls}
        \label{fig:admission-cdf}
    \end{subfigure}
    \caption{Runtime results of the case study taskset}
\end{figure}




\noindent\textbf{Preparations.}
To run the workload on real hardware, CPU and host costs were measured using thread CPU time, and device execution using isolated CUDA event timings. 
The board operated in the default 15-W six-core mode. The case-study analysis uses $\Delta_{cost}=500\,\mu$s and $\alpha=125\,\mu$s as explicit overhead assumptions. 

\noindent\textbf{Reduced analytical pessimism.}
We first analyze the reduced analytical pessimism that is brought by our proposed approach. We use the taskset in Table~\ref{tab:taskset}. Each task has 3 segments (CPU$\shortrightarrow$GPU$\shortrightarrow$CPU) and $T_i=D_i=22$\,ms, using a mix of synthetic and MLP (multilayer perceptron) inference workloads. 
Table~\ref{tab:balanced-lp-results} shows that LP-SB accepts the taskset rejected by PD and EQS. We run this taskset in the described hardware and runtime framework. 
All four policies complete 4,000 jobs over 22\,s without end-to-end deadline misses, suggesting that our LP-SB successfully reduced analytical pessimism compared to the baselines. LP-SB and naive EDF record no preemptions occurring, whereas PD and EQS each incur 1,000.


Fig.~\ref{fig:lp-traffic-sketch} shows the nominal schedule of one period, in which every segment executes for its analysis execution requirements. EQS releases all HA segments within 0.3\,ms of each other, after 6.9\,ms, and assigns $d_2<d_4$ although $\tau_2$ is released after $\tau_4$. Hence, $\tau_2$ preempts $\tau_4$, which costs $2\Delta_{cost}$ on the HA. The remaining HA work then does not fit before the virtual deadlines of $\tau_1$ and $\tau_3$, which is why the analysis rejects EQS. PD has the same behaviors.
The proposed LP-SB LP-SB shortens the first CPU windows, and finds an assignment whose deadlines are non-decreasing in release order ($d_1=d_3<d_4=d_2$), so the HA serves the segments in release order without preemption.
Consequently, later arrivals do not outrank the selected segment, which explains why LP-SB incurs no preemption. Naive EDF incurs none only because all four tasks share the same period and deadline, where all its GPU segments in a period carry the same absolute deadline, so none can preempt another. 
Unlike LP-SB, naive EDF has no schedulability analysis, so it guarantees neither this behavior nor deadlines for other tasksets.

\noindent\textbf{Driver-call cost.}
Following GCAPS~\cite{wang2024gcaps}, each GPU segment issues two IOCTL calls to the driver: an \emph{admission} call before its kernels are launched, which inserts the task's TSGs into the runlist or the pending set, and a \emph{removal} call after completion. 
Fig.~\ref{fig:admission-cdf} shows the round trip of the admission calls\footnote{It measures the wall-clock time from when the userspace thread issues the IOCTL system call to the GPU driver until the call returns, encompassing the full software dispatch path, any runlist update, and the associated hardware context switch if a preemption occurs.}. The latencies form three bands:
\begin{itemize}[leftmargin=*]
    \item Around 30\,$\mu$s: the runlist remains unchanged, and the request is placed in the pending set.
    \item Around 150\,$\mu$s: a request is admitted or removed without handing service from one task to another.
    \item Around 230\,$\mu$s: the driver replaces one task's TSGs with another's, either upon preemption or when completion promotes a pending request. 
\end{itemize}
Under PD and EQS, the admission calls of $\tau_2$, which preempt $\tau_4$ in every job, form the slowest band (about $230\,\mu$s). LP-SB triggers no preemption (Table~\ref{tab:balanced-lp-results}), because its deadlines are non-decreasing in release order (Fig.~\ref{fig:lp-traffic-sketch}).
Removal calls behave alike under all policies, since GPU runlist is updated as each completion hands the GPU to a pending request. Across all calls, the mean round trip is $136$--$163\,\mu$s among four policies, compared with the $421\,\mu$s mean runlist-update overhead reported by GCAPS on
Xavier NX~\cite{wang2024gcaps}. 
All admission calls finish within $\Delta_{cost}$. Among all 32,000 calls, only one removal call under naive EDF exceeds it.

\noindent\textbf{Response time.}
Naive EDF releases each segment as soon as its predecessor completes, so its median response time of each task is only $17$--$22\%$ of the deadline, compared with $66$--$75\%$ under the offset-based policies. In exchange, the offset-based policies are analyzable, and their response times vary less. On average, the 99th percentile exceeds the median by $1.6$--$1.8\%$ of the deadline, vs. $6.4\%$ under naive EDF.

\section{Conclusion}
We presented an offset-driven scheduling framework for real-time tasks on heterogeneous platforms where both the CPU and the accelerator are preemptive under EDF. 
Building on deadline decomposition from distributed real-time systems, we replaced the self-suspension model with per-segment virtual deadlines and fixed release offsets, analyzing each resource by its own EDF demand bound. Unlike distributed deadline assignment, which treats execution costs as fixed, our analysis also bounds the accelerator preemption overhead induced by the assignment itself, together with non-preemptive blocking.

Experiments across diverse configurations show that the proposed approach substantially outperforms existing methods, particularly as the number of CPU cores and accelerator contention increase. The gap widens at higher core counts, where the baseline approaches cannot efficiently manage the shared-resource bottleneck. 
A hardware case study on NVIDIA Jetson demonstrates practical feasibility. Our proposed approach certifies a taskset rejected by PD and EQS, shapes its accelerator traffic to avoid observed preemptions, and meets all end-to-end deadlines during the measured execution.

Future work includes extending the framework to platforms with multiple accelerators and exploring tighter LP relaxations that narrow the gap between the continuous demand bound and the exact discrete test.
 
\small
\bibliography{ref}

\end{document}